\documentclass[sigconf,nonacm,screen]{acmart}

\ifdefined\pdfsuppressptexinfo
\fi

\usepackage{subfig}                             % \subfloat
\usepackage{multirow}
\usepackage{makecell}
\usepackage{enumitem}
\usepackage{tcolorbox}
\usepackage[ruled, linesnumbered]{algorithm2e}

\makeatletter
\renewcommand{\sectionautorefname}{\S\@gobble}
\renewcommand{\subsectionautorefname}{\S\@gobble}
\renewcommand{\subsubsectionautorefname}{\S\@gobble}
\makeatother
\newcommand{\yes}{\ensuremath{\bigcirc}}   % feature supported
\newcommand{\no}{\ensuremath{\times}}      % feature not supported

\newcommand{\ccanested}{CCAnest}
\newcommand{\drealm}{N-Realm}

\newcommand\todo[1]{\textcolor{red}{TODO: #1}}
\newcommand{\sw}[1]{\textcolor{black}{#1}}
\newcommand{\jl}[1]{\textcolor{teal}{#1}}

\makeatletter
\let\@ACM@checkaffil\relax
\makeatother

\begin{document}

\title{Nested Virtualization for Arm CCA\vspace{10pt}}

%% Doubly anonymous: no author names or affiliations in the submission.
%% One author block, in the paper's author order. Authors who share an
%% affiliation are marked with the same number, so that it is written once.
\author{Jian-Lin Li\textsuperscript{1}, Leng-Kai Lin\textsuperscript{1}, Li-Chung Chiang\textsuperscript{2}, Shih-Wei Li\textsuperscript{1}} \vspace{2pt}
\affiliation{\institution{\textsuperscript{1}National Taiwan University \quad \textsuperscript{2}Graz University of Technology}} \vspace{2pt}
\email{\{r12944035, r12922160, shihwei\}@csie.ntu.edu.tw, li-chung.chiang@tugraz.at}

%% In acmart, the abstract must come before \maketitle.
\begin{abstract}

The confidential virtual machine (CVM) ecosystem for Arm is fragmented between legacy systems built on Arm’s Virtualization Extensions (VE), such as the pKVM hypervisor framework, and the newer Arm Confidential Compute Architecture (CCA), which leverages emerging hardware-rooted features. These systems are architecturally incompatible because they rely on disparate hardware primitives and software interfaces. This lack of interoperability limits deployability and migration of established confidential workloads across Arm hardware. We present \ccanested{}, a new system that enables execution of Arm's legacy VE-based hypervisors directly on emerging CCA hardware, bridging the compatibility gap. \ccanested{} uses nested virtualization to efficiently expose VE to a hypervisor running within a Realm, allowing it to execute and host its VMs directly. \ccanested{} inherits CCA's design principles and preserves a small attack surface through hardware-assisted memory shadowing. To our knowledge, \ccanested{} is the first system to run unmodified hypervisors within Arm CCA Realms. It transparently hosts unmodified multiprocessor hypervisors, including pKVM and mainline KVM, allowing them to run and migrate their VMs within the Arm CCA environment.
\end{abstract}

%% CCS concepts. TO VERIFY: confirm these three terms at https://dl.acm.org/ccs and
%% paste the CCSXML block that the tool generates above the \ccsdesc lines.
\begin{CCSXML}
<ccs2012>
   <concept>
       <concept_id>10011007.10010940.10010941.10010942.10010948</concept_id>
       <concept_desc>Software and its engineering~Virtual machines</concept_desc>
       <concept_significance>300</concept_significance>
       </concept>
   <concept>
       <concept_id>10002978.10003006.10003007.10003010</concept_id>
       <concept_desc>Security and privacy~Virtualization and security</concept_desc>
       <concept_significance>500</concept_significance>
       </concept>
 </ccs2012>
\end{CCSXML}

\ccsdesc[300]{Software and its engineering~Virtual machines}
\ccsdesc[500]{Security and privacy~Virtualization and security}
\keywords{Arm CCA, confidential computing, nested virtualization}

\maketitle

\section{Introduction}

The widespread deployment of Virtual Machines (VMs) in multi-tenant, shared infrastructures has elevated critical security concerns. A malicious actor with control of the hypervisor can compromise the integrity and confidentiality of all workloads running in hosted VMs. To mitigate this threat, Confidential Virtual Machines (CVMs) have been introduced. CVMs utilize hardware-rooted trusted execution environments to isolate their guest user's code and data from the privileged hypervisor host, including the underlying host operating system kernel (e.g., Linux).

%leveraging Arm's hardware virtualization extensions (VE), Arm's hardware support for hosting unmodified VMs, to
Driven by the rapid adoption of Arm-based hardware, various CVM frameworks have emerged for the Arm ecosystem~\cite{sekvm,li:security19,pkvm,krustvm24socc}. Due to the lack of hardware-based CVM support, earlier frameworks relied on legacy Arm Virtualization Extensions (VE) to protect CVMs from the host hypervisor. For instance, the pKVM hypervisor framework~\cite{pkvm} retrofits KVM to deploy CVMs, denoted protected VMs (pVMs), that are isolated from the host Linux. %and to protect them from the host Linux kernel on Arm platforms. %including Android-based mobile devices, as well as on cloud servers, that support Arm's hardware virtualization extensions (VE).
%In this paper, we refer to these CVMs as \textit{VE-CVMs}.
%These systems include a trusted hypervisor that serves as the Trusted Computing Base (TCB) to protect the CVMs from a compromised hypervisor that encompasses an entire host Linux kernel. 

On the other hand, Arm recently introduced the Confidential Compute Architecture (CCA) in Armv9.2-A to provide hardware-enforced CVM support via Realm Management Extension (RME). RME introduces a dedicated security state—the Realm world—where a trusted firmware component, the Realm Management Monitor (RMM), works alongside with an EL3 monitor to enforce protection of CVMs, denoted Realms.
%, known as Realms. Unlike prior solutions, CCA incorporates Realm Management Extension (RME), which introduces a new secure hardware environment for executing Realms, isolating them from the hypervisor host. CCA incorporates a trusted firmware component, the Realm Management Monitor (RMM), which, together with a secure monitor, enforces CVM protection. %Although no existing Arm hardware supports CCA, the Linux
The commodity KVM~\cite{cca-kvm,armcca22osdi} has since been extended to host Realms on CCA hardware.
% Trusted Firmware-A (TF-A)
% against the untrusted host
%CCA does not rely on a trusted hypervisor. Instead, 

%As illustrated in \autoref{fig:armcvms}, 

%coexistence of two distinct poses a significant challenge
The two CVM frameworks for Arm diverge fundamentally across their entire stack. %that leverage unique sets of hardware primitives.
pKVM and CCA rely on distinct hardware isolation mechanisms and expose incompatible interfaces to the host and guest, lacking direct interoperability: pVMs cannot execute on or migrate to CCA-enabled systems, and vice versa.
%Further, the two employ unique isolation mechanisms. In pKVM, the hypervisor TCB uses Arm's virtualization extensions (VEs), whereas the RMM uses the RME from CCA to protect its CVMs from the host.
%\jl{ Aster~\cite{kuhne26aster} investigates the gap between two frameworks and extends Android Virtualization Framework (AVF), which is originally built upon pKVM infrastructure to securely host a VM, to enable Arm CCA and support hosting a VM within Realm. However, Aster requires changes to the virtualization infrastructure across the stack} 
pKVM is already used in practice~\cite{aiseal26google}. For example, the Android Virtualization Framework (AVF)~\cite{avf} integrates pKVM to host pVMs. To support such deployments on CCA hardware, previous work~\cite{kuhne26aster} ports the software originally running within pVMs to execute inside CCA Realms. However, this approach neither addresses the heterogeneous hypervisor designs and CVM abstractions across systems nor provides direct execution support for migrating pVMs to the Arm CCA platform.
%As CCA-capable hardware becomes prevalent in the near future, smooth transitions and 
Existing pKVM deployments should run on CCA hardware without modifying the hypervisor or its pVMs. More broadly, users cannot run their own hypervisor~\cite{li:security19,krustvm24socc} inside a Realm today because CCA does not expose Arm VE to Realms. %As we expect the prevalence of Arm hardware with CCA to emerge in the near future, we argue that preserving compatibility with CVM abstractions on Arm platforms is equally important to ensuring a smooth transition and the long-term sustainability of diverse virtualization platforms. %Equally important, as the ecosystem evolves, it is essential to enable seamless deployment and integration across different hypervisor platforms and to avoid intrusive adaptations.
%As CCA-capable hardware becomes prevalent, preserving compatibility across distinct Arm CVM architectures is crucial for ensuring smooth transitions and sustainability.

%across commodity KVM hypervisors
%To address the compatibility challenges, we introduce \ccanested{}, an extended Arm CCA-based framework that bridges divergent hypervisor designs. %By bridging the gap between these two disparate architectural paradigms, \ccanested{} allows unmodified pVMs to execute on CCA-enabled hardware. To achieve the goal, \ccanested{} extends the Arm CCA framework to supports a new CVM abstraction called \drealm{} that supports unmodified pVMs while maintaining backward-compatibility with CCA Realms. 
%ensures backward compatibility on Arm CCA platforms, bridging
%\ccanested{} employs a nested virtualization approach to enable the transparent execution of a legacy, VE-dependent secure hypervisor, such as pKVM, within a Realm. To support this architecture, \ccanested{} exposes a virtualized Arm VE to Realms.

To address the compatibility challenges, we introduce \ccanested{}, an Arm CCA-based framework that bridges divergent hypervisor designs. Unlike previous approaches, \ccanested{} enables nested virtualization, allowing the direct execution of an unmodified, VE-dependent secure hypervisor, such as pKVM, within a Realm. This design enables the hypervisor to instantiate, manage, and run CVMs and support their migration from legacy Arm platforms to environments that support Arm CCA.
%capabilities that are fundamental to but are absent in Arm CCA. %
%Our goal is to avoid changes to intrusive changes, which otherwise compromise portability and burden maintenance. 
Unlike earlier work~\cite{nestedsev26osdi}, which uses nested virtualization to expose the host’s confidential computing features to the guest, \ccanested{} instead virtualizes Arm VE artifacts, including the hypervisor mode (EL2), to Realms.
%to enable an unmodified pKVM hypervisor that leverages VE within the guest environment.
To achieve efficiency, \ccanested{} leverages Arm's hardware extensions for nested virtualization~\cite{armv8_spec}, which provide an optimized trap-and-emulate infrastructure. When executing in a virtualized EL2, it handles most of a Realm's accesses to privileged system registers natively in an in-memory register file, while trapping a small subset of sensitive operations that require emulation.
%\ccanested{} also virtualizes the effect Arm's nested paging for Realms. It employs a shadow paging scheme to fold the translations of the nested page tables managed by a Realm for its guests, to enable access to machine physical memory. Finally, \ccanested{} multiplexes the virtualized interrupt states that a Realm’s hypervisor maintains for its guest onto the underlying hardware, thereby enabling efficient use of Arm's hardware-assisted interrupt virtualization.

%stage-2 page tables (S2PTs) on Arm
In commodity hypervisors such as KVM, all components supporting nested virtualization reside in the host hypervisor and operate directly on guest CPU and memory state. This structure is \textit{incompatible} with Arm CCA and cannot be directly reused to support nested virtualization for Realms. CCA isolates each Realm’s private CPU and memory resources from the host. It confines operations that require access to those resources to the RMM, while delegating more complex functions, such as resource allocation and interrupt virtualization, to the untrusted host hypervisor. %Consequently, existing nested virtualization implementations cannot be used for Realms without modification.
%minimizing the functionality implemented within the RMM 

\ccanested{} builds on established mechanisms for nested CPU, memory, interrupt, and timer virtualization, and restructures them along CCA's trust boundary, retaining CCA's security invariants and a small attack surface. %It builds on established mechanisms for nested CPU, memory, interrupt, and timer virtualization, and places their components in either the RMM or the host. %adopts the design paradigms of CCA and 
\ccanested{} extends the RMM to provide the features that require access to a Realm's private CPU and memory. The RMM provides CPU virtualization, including instruction emulation, context switching, and exception injection. \ccanested{} employs a shadow paging scheme to fold the translations of the stage-2 page tables (S2PTs) managed by a guest hypervisor within a Realm, enabling its guests to access the machine's physical memory. \ccanested{} repurposes the Realm Translation Tables (RTTs), the S2PTs provided by Arm CCA for each Realm, as shadow page tables, denoted shadow RTTs. \ccanested{} tasks the RMM to manage the mappings of shadow RTTs. Consistent with Arm CCA, \ccanested{} relies on the host to provide nested virtualization functionality for interrupts and memory allocation. \ccanested{} multiplexes the virtualized interrupt states that a Realm’s hypervisor maintains for its guest onto the underlying hardware, thereby enabling efficient use of Arm's hardware-assisted interrupt virtualization.

To implement shadow paging, the RMM must reflect the S2PT translations built by guest hypervisors within Realms in the shadow RTTs. This poses a unique challenge to \ccanested{}'s design for Arm CCA. To minimize the attack surface in the original CCA, the RMM keeps its address space minimal, including only mappings of its code and data, but not Realm memory. To access Realm memory, the RMM must create temporary memory mappings and unmap them upon completion. %Traversing guest page tables in PTW requires the RMM to first map a page table at each hierarchical level, then translating them incurring substantial performance overhead. To address this, we introduce a novel approach, \textit{hardware-assisted memory shadowing}, that uses Arm's hardware-assisted translation utility to walk \drealm{}'s S2PTs without mapping them to the RMM's address space. 
%Mapping S2PTs on demand during a page table traversal would otherwise significantly complicate the design and
%Guest page table walks (PTWs) incur severe performance overhead in this architecture.
\ccanested{} extends the RMM to provide a software page table walker (PTW) to synchronize mappings from the Realm guest to the shadow RTTs. 
%Because a Realm's page tables reside in its own address space, the RMM must traverse the RTT to resolve their machine physical addresses.
Crucially, because the guest page tables and the RTT hierarchies are initially unmapped within the RMM's address space, accessing them in the PTW triggers a cascade of page-mapping and unmapping operations, complicating design and degrading performance. To resolve this, the RMM's PTW employs \textit{hardware-assisted memory shadowing}. It uses Arm's address translation (\textit{at}) instruction to have the MMU traverse the RTT, without mapping any RTT page into the RMM's address space. The instruction offers no mode that walks stage 2 alone; \ccanested{} obtains one by executing the two-stage form with stage-1 translation disabled.

To prototype \ccanested{}, we extended the RMM and the KVM host in Linux v6.16 to support nested virtualization in Realms. Unlike prior systems for nested virtualization on x86-based CVM platforms~\cite{nestedsev26osdi,hecate,openhcl2024lpc,intel2023tdxpartitioning}, \ccanested{} supports running unmodified hypervisors within CVMs. In our implementation, an unmodified, trusted pKVM hypervisor runs within a Realm and transparently hosts multiple multiprocessor Linux-based pVMs. The implementation also supports direct migration of pVMs to an Arm CCA environment. As in prior systems~\cite{nestedsev26osdi,hecate,openhcl2024lpc,intel2023tdxpartitioning}, our prototype supports an alternative trust model in which both the guest hypervisor and its host are fully trusted. Under this model, a mainline KVM hypervisor can run nested Linux VMs within a Realm.

%embeds \ccanested{}'s enlightened RMM within a Linux KVM hypervisor
%Since hardware with CCA support remains publicly unavailable, we adopt the strategy from previous work~\cite {pcca2026tc,core-gapped} that mimics an Arm CCA environment to evaluate the performance of the \ccanested{} implementation on existing Arm hardware. \todo{fix.} We conducted the experiment on the Nvidia Jetson Thor~\cite{thor} hardware,
We evaluated the \ccanested{} prototype on emerging Arm hardware equipped with the nested virtualization extension and measured the performance of nested guests across micro-level, server application, and multi-VM workloads with heterogeneous hypervisor/guest settings. In addition, building on the previous design~\cite{yang24apsys,pcca2026tc}, we extended pKVM to migrate a pVM from bare-metal pKVM into \ccanested{} (\autoref{sec:eval:migration}). To our knowledge, \ccanested{} is the first system to run unmodified hypervisors within Arm CCA Realms. 
\section{Background}
\label{sec:background}

\subsection{Arm Virtualization Extensions}

%Virtual machines were traditionally deployed to support more efficient management than running the workloads on bare metal. The hypervisor manages the hardware and provides the virtual machine abstraction for running guest operating systems. Widely deployed commodity hypervisors integrate a full OS kernel to simplify their implementation, reusing the kernel's existing functionality, such as device drivers, schedulers, and resource allocators, to support virtualization features. KVM is built within the Linux kernel to leverage its rich hardware support and functionality.

Arm provides the hardware Virtualization Extensions (VE) to enable an unmodified guest OS running in VMs. Arm VE introduces a new CPU mode, Hyp (EL2), to run hypervisors. EL2 is more privileged than the existing kernel (EL1) and user (EL0) modes.
%and is equipped with banked registers. The initial VE support does not allow an entire OS kernel built for EL1, like Linux, to execute in EL2. KVM uses split-mode~\cite{dall14asplos} virtualization, which relies on a small EL2 layer to context-switch EL1 states between a VM and the Linux host. Arm later introduced the Virtualization Host Extensions (VHE) to enable the host Linux to execute directly in EL2.
%, eliminating this overhead.
%This process incurs non-trivial overhead~\cite{dallatc17}. 
%Hypervisors run in EL2 to control VE features to virtualize hardware resources. 
To virtualize memory, Arm VE provides stage-2 page tables (S2PTs) to support nested paging. When VM is running, the hardware first walks the VM's stage-1 page table (S1PT) to translate guest virtual addresses (gVA) to guest physical addresses (gPA), then traverses the S2PT to translate the gPA to host physical addresses (hPA). %Hypervisors on Arm VE hardware generally enable S2PT when running VMs.
Arm features hardware-assisted interrupt virtualization via two Generic Interrupt Controller (GIC) interfaces. The hypervisor configures the GIC hypervisor interface to control and inject virtual interrupts into virtual machines (VMs). A virtual CPU interface enables guest VMs to perform interrupt acknowledgment (ACK) and end-of-interrupt (EOI) operations directly, eliminating the need to trap to the hypervisor. Arm VE provides two timers: virtual timers used by VMs and physical timers used by the hypervisor host. The hypervisor manages a VM's timer states and injects virtual timer interrupts when the virtual timer expires.
%\todo{add more about GIC?}

\subsection{Nested Virtualization}

Nested virtualization enables hypervisors to run another hypervisor within a VM, which, in turn, can run another VM. Conventionally, the hypervisor that runs on the hardware is called the host hypervisor, or L0. The guest hypervisor is the hypervisor started by L0 within the VM (L1). The VMs (or CVMs) created by the guest hypervisor (i.e., the L1 hypervisor) are generally referred to as nested VMs (L2). For simplicity, we use the terms L0, L1, L2 in the rest of the paper to refer to the respective principals.
To efficiently support nested virtualization, modern solutions leverage hardware virtualization extensions by multiplexing nested hypervisors and their guests on a single physical host. The L0 hypervisors achieve this by virtualizing the hardware virtualization extensions, allowing the L1 to use them as if it were running directly on the hardware.

%The challenge for L0 is to retain the isolation across multiple virtualization layers. For instance, L0 must emulate the effect of VM exits and enters by multiplexing between L1 and L2 on the CPU. The virtualization task can be performed transparently using a trap-and-emulate mechanism that intercepts L1-sensitive operations on privileged hardware features, such as instructions that access system registers or enter the L2 VM. CPU vendors, such as Arm, extended their architectures to support the trap-and-emulate of L1 hypervisors' sensitive operations for nested virtualization.

%However, this mechanism incurs significant overhead. When handling VM exit, the L1 hypervisor frequently accesses privileged system registers that require traps. To mitigate this overhead, hardware vendors provide optimizations that enable L1 to perform register accesses directly without exiting, thereby enhancing performance. The optimizations exploit a key insight that many of these operations do not require an immediate effect, allowing them to be deferred and handled in batched operations, rather than individually.

\noindent \textbf{Hardware Nested Virtualization Extensions for Arm.}
Since Armv8.3-A, Arm has extended the architecture to support running an unmodified hypervisor within a VM. The hardware extensions, denoted \textit{NV/NV1}, virtualize the EL2 mode in addition to EL1 and EL0 on the CPU. It enables the hypervisor to execute both the guest's virtual EL2 (vEL2) and EL1 (vEL1) on hardware EL1. %\todo{This is possible because critical system registers in Arm are banked in both EL1 and EL2 and share the same format. <- misleading, more architecture changes are needed for NV to work.}
Arm provides a trap-and-emulate mechanism that routes guest vEL2's sensitive operations, such as accesses to EL2 system registers, to the L0 hypervisor for emulation. Trap-and-emulate causes significant performance overhead~\cite{neve}. In Armv8.4-A, Arm provides the \textit{NV2} extensions~\cite{armv8_spec} to optimize performance for nested virtualization.
%by reducing the number of traps caused by executing sensitive instructions. %The \textit{HCR\_EL2} register includes an \textit{NV2} bit that controls the corresponding feature.
\textit{NV2} redirects the vast majority of system register accesses executed by vEL2 to a special page in memory, the \textit{VNCR}, to avoid trapping.
%or from the hardware EL1 registers.
Arm NV2 exploits an insight that the registers stored in the \textit{VNCR} affect only the execution of vEL1. Instead of trapping individual instructions, it suffices to first cache the updates, then coalesce and reflect the states to the hardware only upon entering vEL1 from vEL2.  %For redirection to hardware registers, NV2 exploits the fact that several EL2 registers have architecturally equivalent EL1 counterparts with identical formats and semantics, such as \textit{ELR\_EL2} and \textit{ELR\_EL1}. Once enabled, the hardware transparently routes vEL2 accesses to EL2 registers to their EL1 counterparts, instead of trapping.
Arm requires a subset of the vEL2 system register values to be loaded onto hardware EL1 to mimic the EL2 execution environment. For instance, the value stored in the \textit{TTBR0\_EL2} register, which specifies the root-level page table for EL2 mode, is loaded onto the hardware's \textit{TTBR0\_EL1}. %Consequently, even under NV2, instruction accesses to system registers whose modifications have instantaneous architectural effects are still handled via the trap-and-emulate mechanism.
Arm traps guest access to those EL2 registers and redirects it to their EL1 counterparts to emulate the artifact.
%EL2 system registers; their values are loaded into the hardware, resulting in an immediate runtime impact. 
%, a capability already provided by Arm VE for the guest. The idea is that
Since EL1 is shared, the hardware routes events that cause a transition between vEL1 and vEL2 to L0, allowing it to perform a context switch. 
%, which the L0 subsequently context switches the hardware. %Arm NV delegates the L0 hypervisor to context switch the states of the two virtual modes on the hardware.
The hardware support focuses on CPU virtualization; L0 is extended to serve memory and interrupt virtualization.

%On the other hand, the guest hypervisor executing at vEL2 issues instructions that access EL2 system registers, either for read or write operations. On Arm, such instructions are not permitted to execute at hardware EL1 (the mode at which vEL2 is multiplexed). %Under Arm NV, these instructions, when executed in vEL2, are also trapped to L0 for emulation.
%Arm NV routes these operations to the L0 hypervisor that runs at hardware EL2 for emulation.

%Since the hardware's EL1 mode is multiplexed, 
%Arm NV traps L1 vEL2's execution of the \textit{eret} (returns from vEL2 to vEL1/EL0) and \textit{hvc} (enters vEL2 from vEL1) instructions, and passes control to the L0 hypervisor.

%Arm NV extends the \textit{HCR\_EL2} register, which controls virtualization features, with new control bits. %These behaviors used when running vEL2 are controlled by bits in \textit{HCR\_EL2}.
%To execute, the host hypervisor sets \textit{HCR\_EL2.NV} and \textit{HCR\_EL2.NV1} bits entering vEL2. For instance, to execute vEL2 with nVHE mode, L0 sets both the \textit{HCR\_EL2.NV} and \textit{HCR\_EL2.NV1} bits, and clears them entering vEL1/EL0 from vEL2.

% (pointed to by the \textit{VNCR\_EL2} register)
%\todo{add a diagram for VNCR? ensure the contents are correct.}
%\todo{explain when to redirect when to put in VNCR.}

%\begin{figure}
%    \centering
%    \includegraphics[width=\columnwidth]{figures/nv2.pdf}
%    \caption{EL2 register access handling with Arm FEAT\_NV2}
%    \label{fig:nv2}
%\end{figure}

\subsection{Arm-based Confidential Virtual Machines}
\label{sec:background:arm-cvm}

\begin{figure}
    \centering
    \includegraphics[width=\columnwidth]{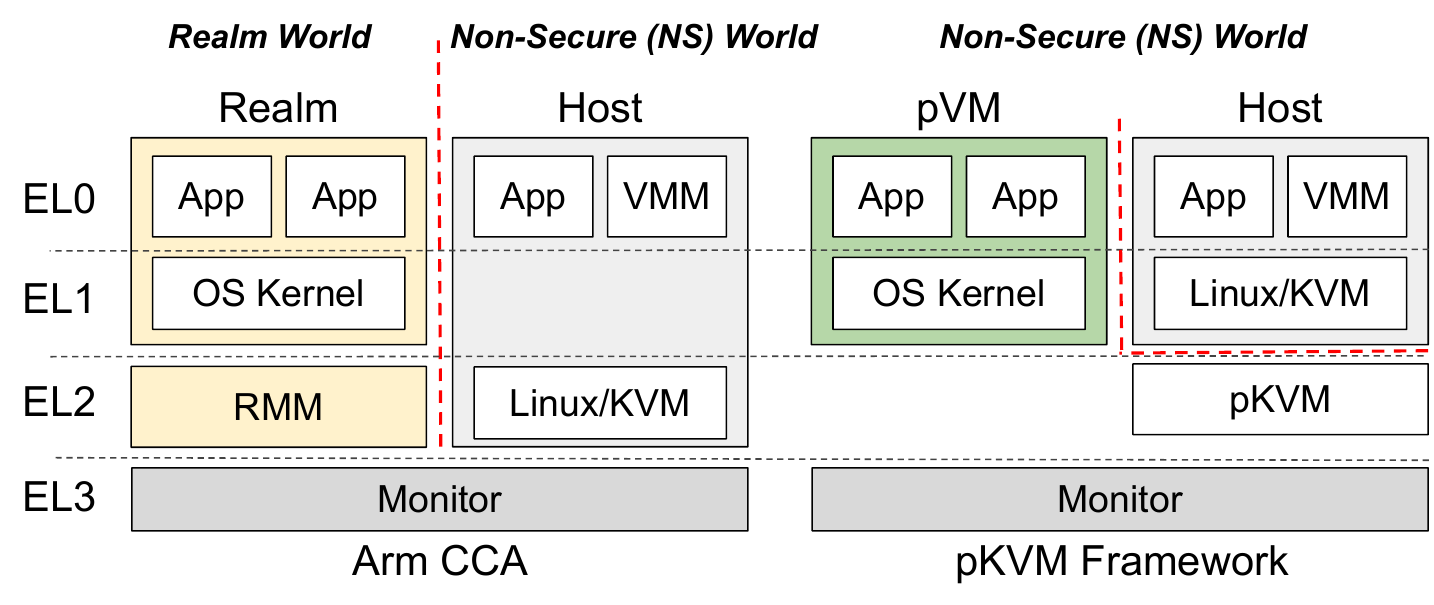}
    \caption{Arm CVMs based on Linux KVM}
    \label{fig:armcvms}
\end{figure}

%\todo{too long}

%\subsubsection{VE-based Virtual Machines}
%legacy Arm hardware with VE features
%Linux has recently been extended to support the Android Virtualization Framework (AVF)~\cite{pkvm},
Earlier efforts~\cite{twinvisor21sosp,twinvisor26tdsc,li:security19,sekvm,pkvm} leverage the legacy Arm VE features to enable CVMs on Arm platforms in the Non-Secure (NS) world. Notably, the pKVM framework~\cite{pkvm} extends the Linux KVM hypervisor to incorporate a trusted pKVM hypervisor to protect CVMs, denoted pVMs, from an untrusted host, which includes KVM and a full Linux kernel (see \autoref{fig:armcvms}). pKVM executes at EL2 within an isolated address space and deprivileges the host to run at EL1. %As shown in \autoref{fig:armcvms}, the  framework extends the Linux KVM hypervisor and incorporates a small hypervisor that serves as the TCB to protect CVMs against the untrusted host. It leverages Arm VE features to isolate the TCB in Arm's EL2 mode, de-privileging the hypervisor host, including the entire Linux in the less-privileged EL1 mode.

pKVM protects the confidentiality and integrity of the pVM's CPU and memory from the untrusted host. It interposes pVM exits to save the vCPU registers from hardware to private memory, which the host cannot access. Before entering the CVM, pKVM loads the saved vCPU registers onto the hardware. To protect pVMs' memory, in addition to the S2PT it manages for each pVM, pKVM enables stage-2 paging when the host runs. pKVM unmaps its own and pVMs' private memory from the host S2PT to prevent access. The pKVM framework delegates to the host complex features that do not require access to the pVM's vCPU or memory, including scheduling, resource allocation, and device drivers. 
%from the host's S2PT while granting the host kernel access to CVMs' shared memory, enabling crucial features, such as paravirtual I/Os. 

%\subsubsection{Arm CCA} 

%The latter allows the host to execute VMs and implement features such as demand paging, VM management, and resource allocation. 
Arm CCA was recently introduced to host CVMs~\cite{armcca22osdi}, called Realms. It provides the Realm Management Extension (RME), enabling a trusted RMM to isolate Realms from the untrusted host that includes a hypervisor and a host kernel such as Linux.
%As demonstrated in \autoref{fig:armcvms},
%the RME offers new memory-protection mechanisms and execution modes to facilitate Realm protection. It relies on a secure firmware, the RMM, that controls the RME feature to protect Realms from the host, support context switches, and expose Secure Monitor Calls (SMCs) to the host.
RME creates a new execution environment, the Realm world, in which Realms and the RMM run. The Realm world is isolated from the NS world, where the host executes. Both worlds include the three privilege levels: EL0, EL1, and EL2.
%The architecture of the KVM prototype for CCA~\cite{armcca-kvm} is shown in \autoref{fig:armcvms}. Note that, unlike CCA, VE-based solutions such as pKVM execute only in the NS world.
%There is also the newly added root world with the highest privileges, which is only for the EL3 mode to execute a monitor. 
As shown in \autoref{fig:armcvms}, the RMM runs in EL2 of the Realm world to interpose exits and enters to Realms, which run in EL0 and EL1, similar to pKVM. The RMM saves the Realm's vCPU states into a private in-memory Realm Execution Context (REC) structure. The RMM exposes the Realm Management Interface (RMI) 
%enabling the host to delegate functionality that requires access to protected Realm resources. The RMI defines a set of commands
that enable the host to manage, schedule, and allocate memory to Realms.
%using Secure Monitor Calls (SMCs) routed through EL3, and forwarded by the monitor to the RMM. The RMM also provides the Realm Service Interface (RSI), through which the Realm can request specific services from the RMM, such as attestation for identity verification or memory-management operations, such as changing the state of a memory region from private to shared, crucial for paravirtualized I/Os.

\begin{comment}
CCA splits each 4KB page, denoted \textit{granules}, into a single Physical Address Space (PAS). Each world has its own PAS. The Non-secure world can access only granules that belong to the NS PAS, while the Realm world can access its own granules and NS granules. The RME hardware checks each memory access against a Granule Protection Table (GPT), managed by the EL3 monitor, which tracks the PAS of each granule to enforce an access control policy. The RMM maintains an S2PT for each Realm called the Realm Translation Table (RTT). CCA tasks the host with allocating Realm memory and RTTs from the NS PAS; the RMM invokes a GPT update to assign the allocated memory to the Realm PAS before assigning it to a Realm.
\end{comment}
Arm CCA provides a hardware mechanism to enforce a memory access control policy for each 4~KB page, denoted \textit{granules}. On every memory access, the hardware checks the Granule Protection Table (GPT), which is managed by the EL3 monitor, to determine granule ownership. The RMM notifies the EL3 monitor to update the GPT to ensure the host cannot access memory assigned to the Realm world. The RMM also maintains a dedicated S2PT for each Realm, known as the Realm Translation Table (RTT). Under Arm CCA, the host allocates Realm memory and RTTs, which the RMM then assigns to the Realm to block further host access.

%Before mapping a newly allocated page to a Realm's RTT, the GPT is updated to transfer the page from the NS to the Realm PAS, prohibiting further host access.
%by calling into the EL3 monitor t
%delegating granules to a Realm (requesting EL3 to switch the granule's PAS from NS to Realm in GPT), and mapping granules to a realm's S2PT called the Realm Translation Table (RTT). A Realm's gPAs are divided into two ranges. The NS world is forbidden from accessing the bottom half of the addresses, which are protected, and the upper half is unprotected. NS granules can back unprotected gPAs to support shared memory. CCA implementations may optionally incorporate encryption (Realm-unique encryption) to protect realm memory at runtime.

%To support Realm protection, Arm CCA introduced a Granule Protection Table (GPT) to support memory access control. The RMM updates the GPT to protect the memory assigned to Realms. Hypervisors on CCA manage and allocate memory but cannot access the memory assigned to VMs. Although no publicly available hardware implementation of Arm CCA exists, Arm recently extended KVM to support CCA~\cite{armcca-kvm}. The KVM implementation leverages Arm's VHE to execute the host Linux kernel and KVM in the EL2 mode in the non-secure world.

Arm CCA delegates interrupt virtualization to the host, which manages the high-level virtualization logic and virtual devices, which are later programmed into the GIC hardware.
%while the RMM validates these configurations and programs them
%\todo{from v12 of host CCA series (RMM v2.0), GIC registeres are passed in the system registers directly rather ran via rec\_entry rec\_exit, so the RMM does not need to program the LRs}
Arm CCA assigns a Realm with the EL1 virtual timer. The RMM forwards the timer register values to the host. If the host concludes that the timer has expired, it injects a virtual interrupt into the Realm by updating the List Registers (LRs) on the GIC.
%configuration value to the RMM, which then programs the hardware GIC's LR register to inject a virtual timer interrupt.

%\sw{CCA employs a simplified approach to timer-interrupt virtualization, delegating the deassertion of the virtual timer-interrupt line to the Realm’s native guest interrupt handler. When the RMM prepares to inject a pending virtual timer interrupt before returning to the Realm, it first audits the state of the underlying hardware's virtual timer. If the interrupt remains asserted, the RMM sets the CNTVMASK bit in the \textit{CNTHCTL\_EL2}  register. This prevents Realm exits to the RMM, allowing the Realm to execute its handler and perform the necessary work to deassert the timer signal. To maintain control over the interrupt lifecycle, the RMM configures the LR for the virtual timer interrupt with the EOI bit set. This ensures that once the Realm EOIs the interrupt, a maintenance interrupt is triggered. This maintenance interrupt forces an exit back to the RMM, which then clears the CNTVMASK bit, unmasking the timer and permitting subsequent interrupts.}

\noindent \textbf{Summary.} The two commodity Arm CVM frameworks, pKVM and CCA, use divergent designs dictated by their hardware invariants, resulting in incompatible CVM abstractions and execution environments (summarized in \autoref{fig:armcvms}). This architectural heterogeneity prevents seamless execution and migration of CVMs across platforms. \ccanested{} addresses this challenge. %Although the Arm ISA remains backward compatible with CCA extensions, 

\section{Threat Model and Assumptions}
\label{sec:threat_model}

We assume a strong adversary who has fully compromised the host software stack in the NS world, including the host OS and hypervisor. This adversary may attempt to inspect or modify memory pages and register states belonging to Realms. We assume the Arm hardware with RME, the RMM, and the EL3 monitor of the \ccanested{} are trusted and bug-free. The RMM protects the confidentiality and integrity of a Realm's CPU and memory against host attackers. Consistent with Arm CCA, we also assume that Realms adopt end-to-end I/O encryption and consider attacks against availability, potentially committed by a host that manipulates scheduling and resource allocation, to be outside our threat model. Side channels, hardware attacks, and physical attacks are also considered out of scope. \ccanested{} faithfully reflects the trust model and security properties (e.g., VM-host and cross-VM isolation) that a hypervisor TCB hosted within a Realm enforces. For a Realm hosting a secure hypervisor, like pKVM, we assume that the TCB of the virtualization stack executing within a Realm is trusted and isolate its CVMs from its untrusted host. %In \ccanested{}, the RMM ensures that the security properties enforced by the guest TCB within a Realm are faithfully maintained.
%The RMM counters Realm escape and cross-VM attacks. 
%a malicious \drealm{} that may exploit the RMM interface to
%We assume the TCB of the hypervisor that executes within a \drealm{} is trusted and correctly enforces security invariants to protect its CVMs from the \drealm{} host and other CVM tenants. \ccanested{}'s protection guarantee is transitive; it prevents the host from tampering a \drealm{}'s CVM. 

%an adversary with physical access to the system capable of performing memory bus snooping or cold-boot attacks, which are mitigated by hardware-level memory encryption. \todo{refer to Arm manual}. 
%\ccanested{} enforces CCA's security invariants to protect \drealm{}s against these threats. As is with CCA, availability attacks (e.g., Denial-of-Service) and
\begin{figure*}
    \centering
    \includegraphics[width=\textwidth]{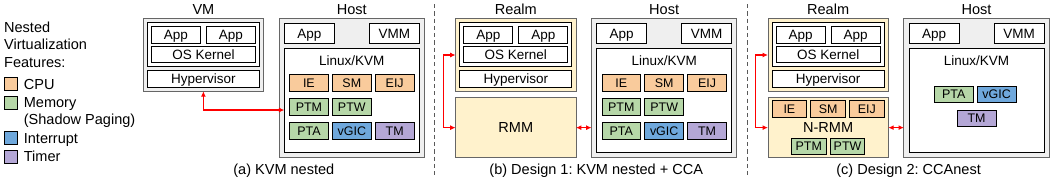}
    \caption{Design Comparison of Nested Virtualization for KVM on Arm. Component Definitions. \textbf{IE:} Instruction Emulation. \textbf{SM:} State Multiplexing. \textbf{EIJ:} Exception Injection. \textbf{PTM:} Shadow PT Manager. \textbf{PTW:} Shadow PT Walker. \textbf{PTA:} Shadow PT Allocator. \textbf{vGIC:} vGIC Emulation. \textbf{TM:} Nested Timer Virtualization.}
    %\Description{Diagram comparing components of nested virtualization for KVM on Arm.} 
    \label{fig:ccanested-arch}
\end{figure*}

\section{Design}
\label{sec:design}

%\subsection{Nested Virtualization Support in KVM Arm}
\subsection{\ccanested{} Design}

Starting with version v6.16, the mainline Linux KVM has been extended to enable nested virtualization on Arm. As illustrated in \autoref{fig:ccanested-arch} (a), the L0 KVM incorporates components that provide nested virtualization support for the CPU, memory, interrupts, and timers. No extension is needed for I/O, as the L1 manages it on behalf of the L2 guest. KVM leverages Arm’s nested virtualization extensions to simplify its design to virtualize Arm VE. 

%thereby permitting CVM frameworks that rely on Arm VE to execute transparently within Realm environments.
KVM currently supports nested virtualization only for NS-world VMs, not for Realms. One design, illustrated in \autoref{fig:ccanested-arch} (b), extends KVM’s existing host-side implementation to Realms. However, nested CPU virtualization and shadow paging require direct access to a Realm’s private CPU and memory state. Granting the host such access would violate Realm isolation. Conversely, moving the entire nested virtualization implementation into the RMM would conflict with CCA’s principle of keeping the RMM minimal. 
%and delegating resource allocation and interrupt virtualization to the host.

\autoref{fig:ccanested-arch}(c) illustrates the architecture of \ccanested{}, which partitions the components required for nested virtualization across CCA's trust boundary. The RMM hosts the components that require access to a Realm's private state: instruction emulation, state multiplexing, exception injection, the Shadow PT Manager, and the Shadow PT Walker. The remaining components reside on the host: the Shadow PT Allocator, vGIC emulation, and nested timer virtualization. This partitioning introduces two CCA-specific challenges. First, because the RMM does not maintain mappings of Realm memory, a software walk of an L1-managed S2PT requires repeated temporary mappings. Second, CCA assigns a single RTT to each Realm, whereas each L1-managed S2PT requires a distinct shadow RTT. \autoref{sec:design:mem} describes how \ccanested{} addresses both challenges. The resulting architecture enables both commodity KVM and trusted hypervisors such as pKVM to run transparently as L1 hypervisors within a Realm and host L2 guests. %The design of \ccanested{} is detailed as follows.

\subsubsection{CPU Virtualization}
Currently, Arm CCA allows Realms to run in vEL0 and vEL1. It does not provide a vEL2, nor does it expose the Arm VE to Realms.
%features This means we cannot run pKVM, which expects to run in EL2, directly within Realms to use VE features.
\ccanested{} addresses the limitations. As Arm provides the hardware nested virtualization extensions to the Realm world, \ccanested{} leverages them to enable nested virtualization within Realms. Like KVM, the RMM in \ccanested{} multiplexes both vEL1 and vEL2 of a Realm on the hardware EL1. Unlike KVM, which routes VM exits to EL2 in the NS world, \ccanested{} dispatches VM exits to EL2 within the Realm world to the RMM.
%allowing the RMM to virtualize a Realm's vEL2.
\ccanested{} utilizes Arm's VNCR redirection support to optimize performance. \ccanested{} delegates VNCR allocation for each Realm vCPU to the host. The RMM transfers VNCRs to the Realm to prevent host access.
%\todo{add a table for all exceptions?} \todo{We didn't mention PAS before?}
\ccanested{} extends the RECs to store EL2 registers. Upon a Realm exit, the RMM identifies the exit reason and injects exceptions into a Realm if L1 handling is required. For instance, it injects an MMIO exception to L1 if it spots an MMIO exit caused by L2. The RMM emulates instructions that must be handled via trap-and-emulate, including those that transition between vEL1 and vEL2, as well as instructions that access system registers and require immediate effect.

The \textit{hvc} instruction is used by EL1 to make hypercalls that request services from the hypervisor running in EL2. The RMM handles \textit{hvc} by injecting a virtual hypercall into the Realm. This is achieved by setting the program counter to the hypercall exception vector specified by the L1 hypervisor and context switching from vEL1 to vEL2. On the other hand, the vEL2 executes the \textit{eret} instruction to conduct an exception return, such as to resume a VM after an \textit{hvc} is handled. \textit{eret} returns from EL2 to a lower privileged mode, e.g., EL1. The RMM traps the invocation of \textit{eret} and emulates it by context switching hardware EL1 from vEL2 to the target mode and setting the program counter to the address specified in the Realm's exception link register \textit{ELR\_EL2}.

\subsubsection{Memory Virtualization}
\label{sec:design:mem}
Executing an L2 within a Realm requires navigating three layers of address translation: first, the L2 S1PT translates an L2 guest virtual address (gVA) to an L2 guest physical address (gPA); second, an \textit{L1-managed L2-S2PT} translates that L2 gPA to an L1 gPA; and finally, the RMM-managed RTT translates the L1 gPA to the host physical address (hPA). Additionally, the L1 secure hypervisor manages an \textit{host S2PT} that uses an identity map for host access control. This creates an architectural conflict with Arm CCA, which assigns each Realm to a single RTT that supports only two address translation layers.
%multi-layered translation scheme 

\ccanested{} employs a shadow paging scheme to concatenate the translation of L1-managed S2PTs with the RTT that the RMM manages for L1, into a single translation. In addition to the \textit{RTT} originally managed by the RMM for each Realm, \ccanested{} builds a shadow page table, denoted \textbf{\textit{shadow RTT}}, for each S2PT that a L1 manages. When the shadow RTT is used in conjunction with an S1PT (e.g., L2's S1PT), end-to-end address translations can be performed, from the L2 gVA to the hPA.
%A naive approach that tasks \drealm{}'s hypervisor to manage RTTs used by the hardware directly poses security risks. Alternatively, 
%As shown in \autoref{fig:cca-paging}, the RTT translates the L1 gPA to the hPA on the hardware.
%The challenge here is that the L1 hypervisor also manages an S2PT for each of its L2. To reflect the translation schemes of these S2PTs to ensure correct memory translation, , similar to KVM. %\drealm{}'s pKVM hypervisor manages, to \textit{shadow} their mappings, reflecting the memory translation schemes that a \drealm{}'s TCB, the pKVM hypervisor, constructs for different entities, including its host and each pVM.
%A shadow RTT concatenates translations into a single one served by the nested-level translation. \autoref{fig:cca-paging} demonstrates that: for a given L2 VM, two translations, respectively performed by the S2PT (managed by the Realm's guest hypervisor) that translate from L2 gPA to L1 gPA, and L1's RTT, which translates L1's gPA to PA, are folded into a single translation: L2 gPA to PA, conducted by the respective shadow RTT. 
The RMM context switches shadow RTTs to the hardware to reflect the intended memory translation effects of a Realm. When the Realm traps due to \textit{eret}, the RMM infers the value of the \textit{VTTBR\_EL2} register from VNCR, where the base of the L1-managed S2PT is saved, and context switches the hardware's \textit{VTTBR\_EL2} to the respective shadow RTT. 
%\todo{don't we also look at VTCR\_EL2?}
%when transitioning between a \drealm{}'s lower-privileged mode and the vEL2. Before entering vEL2 from a CVM or the host, the RMM switches the L1-RTT to the hardware, whereas before switching from vEL2 to the host or CVM, the RMM switches the corresponding shadow RTT to the hardware. 
%multiplexing different \drealm{} entities during

%\autoref{fig:ccanested-arch} (c) shows that, to support shadowing paging, 
CCA splits page table management from resource allocation. \ccanested{} ensures consistency with CCA’s established design, preserving its security invariant and deployability. It extends the RMM to provide a \textit{Shadow PT Manager (PTM)} and a software-based \textit{Shadow PT Walker (PTW)} that require access to a Realm's private memory, while offloading allocation of shadow RTT and memory to the host. The Shadow PTM manages mappings of shadow RTTs, while the Shadow PTW traverses the L1-managed S2PTs.

\noindent \textbf{Shadow Page Fault Handling.}
%\ccanested{} routes all RTT page faults to the RMM, which enables the RMM to manage
\ccanested{} extends the RMM to handle page faults triggered by shadow RTTs. %in the case when a \drealm{} executes pKVM, this address may be either the \drealm{} CVM's gPA or the host gPA. For the former, since the RMM is only aware of a \drealm{}'s gPA-to-PA mappings, but not its CVMs, it cannot handle page faults effectively. To address this issue,
%When a fault occurs when executing an L2, the RMM first invokes the \textit{Shadow PTW} to traverse the Realm's L1-managed S2PT to acquire an L1 gPA. If the page is unmapped, the RMM injects a page fault into the Realm, informing the L1 to allocate a gPA and handle the fault. L1 resumes L2 after the fault is resolved. Since that address remains in the shadow RTT, a page fault traps the L2 to the RMM, in which it invokes the \textit{Shadow PTW} to re-acquire the L1 gPA, then passes it to the host to allocate an hPA. When the host returns, the RMM forwards the hPA to the \textit{Shadow PTM}, which establishes a mapping from the L2 gPA to the hPA in the faulting shadow RTT, finally resolving the page fault.
When a page fault occurs during L2 execution, the RMM invokes the \textit{Shadow PTW} to traverse the Realm's L1-managed S2PT to acquire two pieces of information: (1) faulting L1 gPA and (2) attributes, such as the permission setting. If the gPA is unmapped, the RMM injects a page fault into the Realm, prompting the L1 hypervisor to allocate a gPA and resolve the fault. When the L2 is resumed, since the address remains unmapped in the shadow RTT, a subsequent access traps to the RMM again. The RMM then invokes the \textit{Shadow PTW} to acquire the newly allocated L1 gPA and forwards the fault to the host, which passes a granule for the mapping through an RMI. The RMM translates the L1 gPA to the hPA through the RTT, and builds the L2 gPA-to-hPA mapping in the shadow RTT only if the granule matches this hPA.
%and forwards it to the host to map the underlying hPA. %\jl{Upon host return, the RMM invokes \textit{Shadow PTW} again to retrieve the backing L1 gPA and its permission setting from the L1-managed S2PT. The L1 gPA is used to validate the mapping as described in \autoref{algo1}; the permission setting and the hPA are passed to the \textit{Shadow PTM}, which builds the L2 gPA-to-hPA mapping in the faulting shadow RTT.}
%Upon host return, the hPA is passed to the \textit{shadow PTM}, 

%Furthermore, to remain consistent with CCA’s least-privilege principle, \ccanested{} delegates the physical unmapping of granules to the untrusted host. This ensures that resource management remains outside the TCB. More details are provided in \autoref{sec:design:challenge}.
%As mentioned in \autoref{sec:design:pagefault}, in \ccanested{}, to resolve a page fault from a given shadow RTT, the RMM must walk the pKVM's respective S2PT to retrieve the faulting gPA.

The traversals of S2PTs, done by the \textit{Shadow PTW}, pose unique challenges because the RMM, by default, cannot access Realm memory, which is unmapped in the RMM's address space.
%As mentioned in \autoref{sec:background:arm-cvm}, CCA adopts a least-privilege principle and maps only essential memory to the RMM's execution, such as its code and data, to the RMM's address space.
CCA adopts the least-privilege principle to reduce its attack surface. The RMM's address space includes minimal persistent mappings for its code, data, and stack, which are essential for execution. At runtime, the RMM temporarily maps memory into its address space when needed and unmaps it when the mapping is no longer in use. This differs from legacy hypervisor designs that persistently map the entire physical memory to the virtual address space. 
%todo{not really true, nVHE EL2 does not have the entire physical memory mapped. JL: I think what we claim here is fine. legacy hypervisor can refer to EL1 and EL2 hypervisor altogether.}

One approach to address this challenge is to maintain a persistent mapping of all Realm memory within the RMM's address space. However, this approach increases the RMM's attack surface and conflicts with Arm CCA's design principles. Alternatively, to preserve a small address space, the RMM can create a temporary mapping for the page table at each level during S2PT traversal and unmap it immediately after use. In the RMM, constructing each temporary mapping requires resolving the hPA of the L1-managed S2PTs, which are addressed in L1 gPAs. The RMM can traverse the RTT hierarchy to obtain the hPA corresponding to an L1-managed S2PT. However, the RTTs themselves are not mapped into the RMM’s address space. Consequently, to translate the L1 gPA of an L1-managed S2PT at a given level, the RMM must first map all RTT entries at every level involved in the translation of that L1 gPA, and unmap them once the traversal is complete. By default, the RTT includes 4 levels. This means that locating the tables of a 4-level L1-managed S2PT alone requires 16 map-unmaps of RTT pages. These frequent operations add performance overhead.

\begin{figure}
    \centering
    \includegraphics[width=1\linewidth]{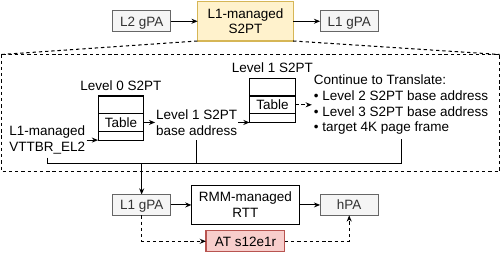}
    \caption{Hardware-assisted shadow PTW using \textit{AT} to translate L1 gPA of a 4-Level L1-managed S2PT}
    \label{fig:at}
\end{figure}

\noindent \textbf{Hardware-Assisted Memory Shadowing.}
We introduce a hardware-assisted memory shadowing scheme to optimize the cost in RTT traversals in building a Shadow PTW within the RMM. Arm's \textit{at} (address translation) instruction lets software ask the MMU to translate an input address for an intended read or write access, in either a single-stage or a two-stage mode. It reports the result in the \textit{PAR\_EL1} register: the output address if the walk completes, or an error value otherwise.

However, the \textit{at} instruction does not support traversing a standalone RTT, the RMM-managed S2PT; its single-stage translation mode supports traversal of an S1PT, but not an S2PT. It traverses S2PTs only in the two-stage translation mode, in which both the S1PT and the S2PT are traversed. \ccanested{} executes the two-stage mode with stage-1 translation disabled, so that the MMU walks the RTT alone. KVM's nested virtualization support also executes \textit{at}, but for a different purpose: it emulates an \textit{at} instruction issued by a guest hypervisor~\cite{linux616at}. \ccanested{} instead uses \textit{at} inside the Shadow PTW to simplify its implementation.
%Specifically, the RMM employs the approach to translate an input L1 gPA into the corresponding hPA by traversing a Realm's RTT. 
%address translation capabilities~\cite{armv8_arm} Our work builds on a novel approach that leverages the \texttt{at} instruction

%the following registers before executing the \textit{at} instruction. The stage-1 page table of L1 translates from L1 gVA to L1 gPA. As the goal is to translate directly from L1 gPA, the RM
%\todo{sw: include a write-up like in line 209 for the new setting}
%\textit{at s12e1r}
We use Arm's \textit{at s12e1r} instruction to translate an L1 gPA into a corresponding hPA as illustrated in \autoref{fig:at}. Before executing the instruction, the RMM makes the following changes temporarily and restores the settings afterward. It first clears the \textit{TGE} and sets \textit{E2H} bits in the \textit{HCR\_EL2} register such that the \textit{at} instruction performs a two-stage address translation as if executing from EL1. It also sets the \textit{VM} bit in \textit{HCR\_EL2} to enable stage-2 translation. To support a stage-2-only traversal, the RMM explicitly clears the \textit{M} bit in Arm's \textit{SCTLR\_EL1} register to disable paging for EL1 execution. This effectively bypasses stage-1 translation and proceeds with stage-2 translation using the L1 gPA. The RMM also updates the hardware's \textit{VTTBR\_EL2} to point to the faulting Realm's RMM-managed RTT, which translates the L1 gPA to the correct hPA.
In \ccanested{}, the RMM ensures that the host cannot invalidate this translation while a shadow RTT still uses it. 

Each walk involves (1) saving and restoring three system registers (\textit{HCR\_EL2}, \textit{SCTLR\_EL1}, and \textit{VTTBR\_EL2}) and (2) executing the \textit{at} instruction. The RMM reserves a VMID that is assigned to no Realm for this walk, thus avoiding TLB conflicts while a Realm executes. The RMM invalidates the TLB entries of the reserved VMID on the local CPU after each walk. The \textit{at} walk adds no cache footprint compared to a software walk.

\noindent \textbf{Shadow RTT Synchronization.} 
\ccanested{} ensures that shadow RTTs accurately reflect S2PTs managed by the L1 hypervisor. The synchronization mechanism can be implemented using a memory trace~\cite{kvm2007, xen03sosp} by write-protecting the L2 S2PTs managed by the secure hypervisor. This, however, requires identifying pages used as S2PTs and handling write faults caused by page table updates, thereby adding performance overhead and development complexity. 
%\ccanested{} adopts a : rather than intercepting every individual S2PT modification, which would incur prohibitive performance overhead. 
Instead, \ccanested{} adopts the same design as KVM, synchronizing shadow page tables after the L1 hypervisor invalidates the TLB following page table updates to ensure translation consistency. \ccanested{} traps TLB maintenance operations to the RMM to capture explicit updates to L2 S2PTs. The RMM handles the trap, reconciles the conflicting entries between a \drealm{} CVM's S2PT and the shadow RTT, and performs the intended TLB maintenance.
%defers synchronization until \drealm{}'s hypervisor issues architectural TLB maintenance operations. This approach leverages \ccanested{}'s 
As in KVM, we assume that L1 enforces the break-before-make sequence~\cite{armv8_spec} to invalidate old entries before making an update, such that the PTW receives synchronous results.

\noindent \textbf{VMID assignment.} The RMM currently allocates a single VMID for a given Realm. However, because \ccanested{} supports multiple translation contexts within a single Realm, we extend the RMM to allocate a unique VMID to each shadow RTT. This approach leverages hardware-level TLB tagging to enforce strict isolation between entities.
%while optimizing performance by enabling the hardware to cache translation results.
%across multiple active shadow RTTs.
%and distinguish 
%maintaining a single VMID would lead to incorrect TLB behavior and cross-entity data leakage. To address this, \ccanested{} extends

\noindent \textbf{Stale shadow mappings.} In CCA, the host can ask the RMM to unmap a page from the RTT of a running Realm (\texttt{DATA\_DESTROY} in \autoref{table:rmi}) without the Realm's consent~\cite{ArmRmmSpecV1}. In \ccanested{}, a Realm has shadow RTTs in addition to its RTT, so such an RMI can leave them inconsistent: the RTT no longer maps the page, but a shadow RTT still does. The RMM therefore reference-counts the shadow RTT entries that map to each hPA, and rejects \texttt{DATA\_DESTROY} for a page in the RTT unless the L1 hypervisor has released the page and its count is zero. The host thus cannot reclaim a page that an L2 guest still maps. %\todo{check.}

\subsubsection{Interrupt Virtualization}
\label{sec:design:interrupt}

To support nested virtualization, \ccanested{} builds on Arm CCA's baseline interrupt virtualization function split, but extends the RMM to support hardware multiplexing of GIC states between the L1 and L2. The RMM maintains a shadow GIC state in its private memory that keeps the configuration of the GIC hypervisor interface (e.g., LR, control registers), which the L1 hypervisor manages. When NV2 is enabled, L1's read or write access to the hypervisor interface is redirected to the VNCR. Before executing an L2 guest, the RMM extracts the L1-configured GIC states from the VNCR to the shadow state and context switches to the GIC hardware. Conversely, when the L2 exits to L1, the RMM saves the GIC hardware state to the shadow states and restores the hardware with L1's GIC state.

When an interrupt intended for L1 occurs while the CPU executes at L2, writing the LRs at this point would incorrectly inject the interrupt into L2 rather than L1. To handle this scenario, in addition to updating the GIC, we leverage exception injection to resume execution in the L1 interrupt handler. This ensures that L1 can handle its own interrupts properly.

\noindent \textbf{Timer Interrupt.} 
In \ccanested{}, to support nested virtualization, we expose the EL1 physical timer, in addition to the EL1 virtual timer, to a Realm; the former is assigned to the L1, and the latter to the L2. We reuse KVM's virtualization support for timers and employ the same mechanism and hardware GIC configuration as in the baseline CCA to virtualize interrupts for both timers. Specifically, the baseline RMM clears the \textit{HW} bit and the physical INTID (\textit{pINTID}) field in the LRs within the shadow state, making a Realm's timer interrupt handling purely virtual, preventing a direct link between virtual and physical interrupts, and preserving CCA's interrupt semantics.

\begin{figure}
    \centering
    \includegraphics[width=\columnwidth]{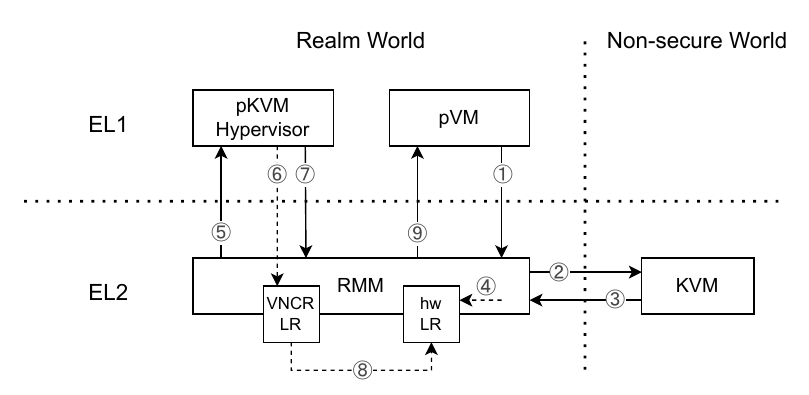}
    \caption{Timer interrupt virtualization in \ccanested{}}
    \label{fig:nested-timer-interrupt}
\end{figure}

\autoref{fig:nested-timer-interrupt} illustrates the workflow of timer interrupt handling and virtual interrupt injection for a Realm hosting a pKVM hypervisor at L1 and a pVM at L2. (1) A hardware timer interrupt occurs while executing in the L2, causing an exit to the RMM. (2) The RMM forwards the relevant timer register values to the host KVM. (3) KVM injects a virtual interrupt into pKVM by programming the hardware LRs. (4) The RMM updates the Realm's execution context to vEL2 via exception injection. (5) The interrupt is observed by the L1 hypervisor when it resumes execution. (6) Upon receiving the interrupt, L1 injects a virtual interrupt into its L2 by programming LR values into the VNCR-backed LRs. (7) L1 then executes an \textit{eret} instruction to return to pVM, which is trapped and emulated by the RMM. (8) During this transition, the RMM intercepts and adjusts the LR values programmed by pKVM from the VNCR and installs the modified values into the hardware LRs. (9) Finally, when the L2 resumes execution, the updated LR values cause the virtual interrupt to be delivered, completing the interrupt injection path.

%shown in the figure.

\section{Implementation}
\label{sec:impl}

\begin{table*}[h]
    \small
    \centering
    \caption{New and Extended RMIs}
    \label{table:rmi}
    \begin{tabular}{|l|l|l|}
        \hline
        \textbf{RMI} & \textbf{Status} & \textbf{Description} \\ \hline
        \texttt{SRTT\_CREATE} & New & Initialize and allocate root table for a shadow RTT \\ \hline
        \texttt{GRANULE\_DELEGATE} & Extended & Delegate a granule to a Realm and the assigned RTT\\ \hline
        \texttt{GRANULE\_UNDELEGATE} & Extended & Undelegate a granule from a Realm and the assigned RTT\\ \hline
        \texttt{DATA\_CREATE\_UNKNOWN} & Extended & Map a private granule to gPA in an RTT \\ \hline
        \texttt{DATA\_DESTROY} & Extended & Unmap a private granule from a  gPA in an RTT \\ \hline
        \texttt{RTT\_MAP\_UNPROTECTED} & Extended & Map a shared granule to a gPA in a RTT \\ \hline
        \texttt{RTT\_UNMAP\_UNPROTECTED} & Extended & Unmap a shared granule to a gPA in an RTT \\ \hline
        \texttt{RTT\_CREATE} & Extended & Create a non-leaf page table in an RTT\\ \hline
        \texttt{RTT\_DESTROY} & Extended & Destroy a non-leaf page table in an RTT \\ \hline
        \texttt{RTT\_FOLD} & Extended & Fold multiple RTT entries into their parent \\ \hline
    \end{tabular}
\end{table*}

%\todo{mention we virtualize nVHE not VHE}

%\todo{discuss huge page support somewhere}

\begin{figure}
    \centering
    \includegraphics[width=\columnwidth]{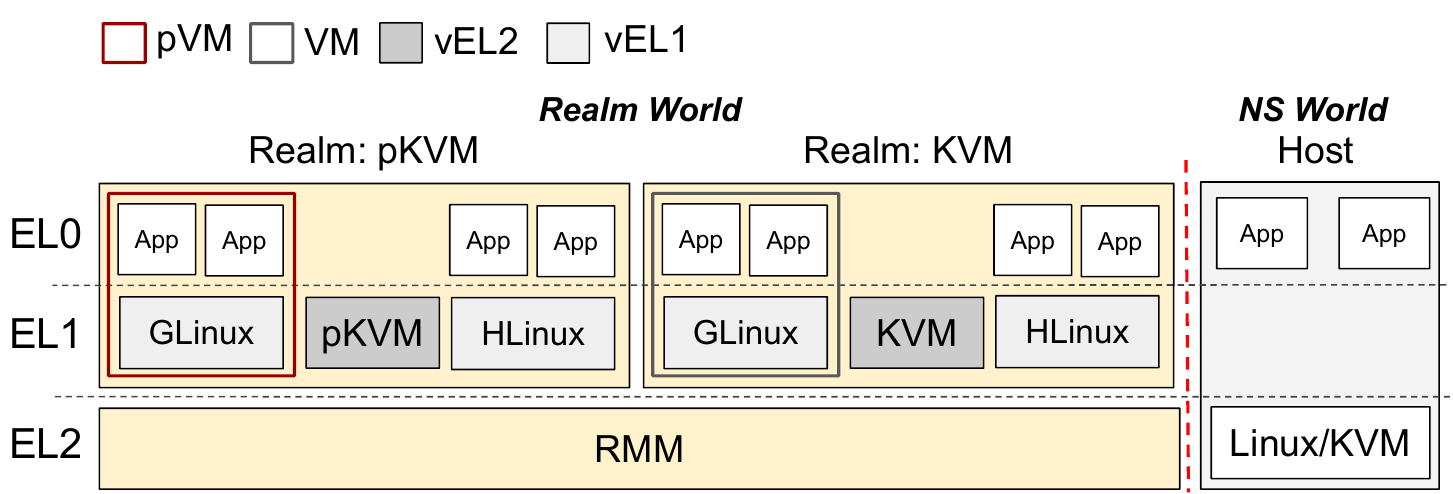}
    \caption{\ccanested{} Implementation: H/GLinux: Host and Guest Linux (EL3 monitor is unchanged and omitted)} %\todo{Redraw this figure: the host VMM is kvmtool, not QEMU. QEMU runs the pVMs on pKVM.}}
    \label{fig:ccanest:impl}
\end{figure}

We prototyped \ccanested{} based on mainline Linux v6.16 and RMM cca/v4~\cite{cca-rmm}. \autoref{fig:ccanest:impl} shows the architecture of the \ccanested{} implementation, which currently supports executing an unmodified pKVM hypervisor, as well as KVM, within the Realm, to host pVMs and VMs, respectively. We ported the changes from Linaro-Linux~\cite{cca-kvm} to mainline Linux v6.16 to enable Arm CCA on the host. We extended the RMM to support all \ccanested{} features that require access to Realm's private states, based on the proposed design, and exposed new RMIs (see \autoref{table:rmi}) to the host Linux. We extended the host Linux to invoke these RMIs, enabling the creation and management of Realms with nested virtualization support. 

Arm CCA, by default, provides RMIs to the host to manage a single RTT per Realm. To enable the host to manage multiple RTTs per Realm, we introduced a new RMI, \textit{SRTT\_CREATE} to support the creation of multiple shadow RTTs within a single Realm. \textit{SRTT\_CREATE} pre-allocates the root-level page table and a unique VMID for each shadow RTT. We further extended the RTT maintenance RMIs (presented in \autoref{table:rmi}) to allow the host to specify which shadow RTTs to target.
%such as \texttt{RTT\_*} and \texttt{DATA\_*} RMIs listed

\autoref{tab:loc} shows our \ccanested{}'s implementation effort, measured in LoC in RMM. Also, we changed 904 LoC in the L0 host Linux kernel to support the new RMM design, including RMI interface adaptation and RTT selection support.
We use kvmtool to launch the L1 hypervisor as a Realm guest, along with its L2 guests. Launching the L1 requires both CCA support~\cite{cca-kvmtool} for Realm creation and nested virtualization support~\cite{kvmtool_nv615}, including GIC maintenance IRQ support required by the guest hypervisor. Since the CCA support and nested virtualization support were implemented in separate downstream kvmtool branches, we integrated them into our final kvmtool implementation.
%\jl{Since CCA support in kvmtool is not upstreamed yet, to support Realm execution alongside nested virtualization, we applied patches for the GIC maintenance IRQ support ~\cite{kvmtool_nv615} required by the nested hypervisor into downstream kvmtool~\cite{cca-kvmtool} with CCA support, thereby enabling L1 boot.}

\begin{table}[h]
    \small
    \centering
    \caption{Lines of code changed in \ccanested{}'s RMM}
    \label{tab:loc}
        \begin{tabular}{|l|l|l|l|}
            \hline
            \textbf{Component} & \textbf{LoC} & \textbf{Component} & \textbf{LoC}\\ \hline
            Instruction Emulation (IE) & 777 &
            State Multiplexing (SM) & 1,121 \\ \hline
            Exception Injection (EIJ) & 241 &
            Shadow PT Walker (PTW) & 601 \\ \hline
            Shadow PT Manager (PTM)& 1,816 &
            \textbf{Total} & 4,556 \\ \hline
        \end{tabular}
\end{table}

%\paragraph{Guest Virtual EL2 Mode Enablement} We extended the RMM to set three bits: \textit{NV}, \textit{NV1}, and \textit{NV2} in the \textit{HCR\_EL2} register to enable a virtual EL2 mode (\textit{vEL2}) over the hardware's EL1 mode. \ccanested{} uses the \textit{NV} bit to trap sensitive instructions executed by pKVM to the RMM, allowing it to emulate their effects. \ccanested{} leverages the \textit{NV2} bit to redirect these sensitive instructions that access registers to the \textit{VNCR} page in memory. To support the redirection, we extended the RMM to allocate the \textit{VNCR} page before executing a Realm. To execute pKVM, \ccanested{} utilizes the \textit{NV1} bit to enable a non-VHE environment.
Our implementation utilizes Arm's nested virtualization extensions. The RMM sets three bits in the \textit{HCR\_EL2}, \textit{NV}, \textit{NV1}, and \textit{NV2} registers to enable vEL2 mode over the hardware's EL1. The \textit{NV} bit traps sensitive instructions executed by pKVM to the RMM, allowing it to emulate their effects. The \textit{NV2} enables redirecting system register accesses made from vEL2 to the \textit{VNCR} in memory to reduce trappings. We set the \textit{NV1} bit to enable a non-VHE environment to execute a secure hypervisor. Exposing VHE to Realms is out of scope of our work. \ccanested{} supports GICv3 and virtualizes its hypervisor interface, allowing the L1 hypervisor to leverage it to inject virtual interrupts into the L2 guest.

\begin{table}[htbp]
\caption{Trapped Instructions}
\label{tab:trap:insts}
\small
\centering
% \columnwidth keeps it in one column. 
% |l|X| keeps column 1 snug to the text, and lets column 2 wrap perfectly.
\begin{tabular}{|l|p{5.2cm}|}
\hline
\textbf{Category} & \textbf{Operations / Registers} \\ \hline
MSR/MRS & mair\_el2, vbar\_el2, amair\_el2, sctlr\_el2, cptr\_el2, ttbr0\_el2, tcr\_el2, afsr0\_el2, afsr1\_el2, contextidr\_el2,  sp\_el2, hpfar\_el2\\ \hline
TLB Maintenance & \textbf{S1PT mgmt:} vmalle1, vae1, aside1, vaae1, vale1, vaale1; \textbf{L2 VM S2PT:} ipas2e1, alle1, vmalls12e1. \\ \hline
%\textbf{VM S2PT} (e.g. vmalls12e1), \textbf{VM S1PT} (e.g. vmalle1), \textbf{vEL2 S1PT} (e.g. alle2) \\ \hline
vEL1/vEL2 Switch & eret, hvc \\ \hline
\end{tabular}
\end{table}

%\begin{table}[htbp]
%\centering
%\caption{\jl{Trapped TLB Instructions}}
%\label{tab:trap:tlb}
% \columnwidth keeps it in one column. 
% |l|X| keeps column 1 snug to the text, and lets column 2 wrap perfectly.
%\begin{tabular}{|l|l|}
%\hline
%\textbf{TLB instruction target} & \textbf{Instructions} \\ \hline
%L2 VM S2PT & ipas2e1, alle1, vmalls12e1 \\ \hline
%L1 hypervisor S1PT & vmalle1, vae1, aside1, vaae1, vale1, vaale1 \\ \hline
%\end{tabular}
%\end{table}

\autoref{tab:trap:insts} shows the instructions executed by Realms that \ccanested{} traps and emulates in order to support nested virtualization. This includes MSR and MRS instructions for accessing system registers that have immediate effects on Realm execution in vEL2, TLB maintenance instructions, and instructions that cause a vEL1/vEL2 mode switch. Aside from those we trap, most MSR/MRS instructions that access sensitive registers are redirected to the VNCR. We trap TLB maintenance instructions issued by the Realm in vEL2 to synchronize the S2PT updates with their respective shadow RTTs (see \autoref{sec:design:mem}). We also trap vEL2's use of TLB maintenance instructions on its own EL2 S1PT to emulate their impact in the RMM. 

\section{Evaluation}
\label{sec:evaluation}

We validated the functional correctness of our \ccanested{} prototype in an emulated, fully capable Arm CCA environment on QEMU~\cite{cca-stack}, and evaluated \ccanested{} on Arm hardware with nested virtualization extensions, while mimicking CCA.

\noindent \textbf{Experimental Setup.}
% of LPDDR5X
Because Arm hardware with CCA support (\textit{FEAT\_RME}) remains unavailable, we adopt an established methodology~\cite{pcca2026tc,core-gapped} to compile and link our modified RMM directly to the Linux host. We do not use the approach proposed by OpenCCA~\cite{opencca} because it requires flashing custom firmware, which is currently infeasible on Arm hardware with nested virtualization extensions. As in previous work~\cite{pcca2026tc,core-gapped}, we run the RMM in the EL2 of the NS world and add a cost function to the respective paths to account for the round-trip world-switching cost between the host, the EL3 monitor, and the RMM on an actual CCA platform. In addition, we instrument a cost function to account for the cost of GPT updates, which require the RMM to make an SMC to switch to the EL3 monitor and back. Due to the lack of hardware support for \textit{FEAT\_MEC}, all Realms' memory remains unencrypted.

Based on the aforementioned approach, we evaluated the \ccanested{} prototype on an Nvidia Jetson Thor platform~\cite{thor}, which features a 14-core Armv9.2-A Neoverse V3AE processor (without \textit{FEAT\_RME}) equipped with Arm's nested virtualization extensions, 128~GB RAM providing 273~GB/s of bandwidth, a 1~TB NVMe SSD, and a 4x 25 GbE network interface card. 
%and Arm’s Fast Models performs too slow to run real application workloads and lacks cycle-accurate timing, we retrofit and evaluate our implementation on Nvidia Jetson Thor with 14-cores ARMv9.2-A Neoverse V3AE  up to 2.6 GHz, 128 GB of LPDDR5X RAM  with 273 GB/s bandwidth, 1 TB NVMe SSD for storage, and a 4x25 GbE networking card.  For client-server experiments, the clients ran on an x86 machine with a 20-core Intel i7-12700K up to 5GHz and 32 GB RAM. The clients and the server communicated via a 10 GbE network connection.
We tested nested virtualization performance of mainline KVM in Linux v6.16, and \ccanested{}. For the guest hypervisor and non-nested setup, we used the downstream pKVM~\cite{pkvm-code} maintained by Google and the mainline KVM in Linux v6.16 to host pVMs and VMs, respectively. We use a patched kvmtool (see \autoref{sec:impl}).

We emulate the timer-masking effect on non-CCA hardware, as in previous work~\cite{pcca2026tc}. On hardware with \textit{FEAT\_RME}, the RMM masks pending timer interrupts until a Realm finishes handling interrupts, through the \textit{CNTPMASK} and \textit{CNTVMASK} bits in \textit{CNTHCTL\_EL2}. The Jetson Thor hardware lacks \textit{FEAT\_RME}, so we instead set the \textit{IMASK} bits in the control registers for the physical and virtual timers, \textit{CNTP\_CTL\_EL0} and \textit{CNTV\_CTL\_EL0}, before guest entry. Because L1 hypervisors rely on these bits to manage interrupt injection to their guests, the RMM additionally tracks the intended \textit{IMASK} state. This workaround is used strictly for evaluation on hardware lacking \textit{FEAT\_RME} and is not a requirement for \ccanested{} to support Arm CCA.

For the performance results presented below, \textbf{VM} refers to L1 unprotected VM on the mainline KVM, \textbf{pVM} refers to L1 pVM on pKVM, \textbf{L2-*} refers to nested guests hosted on L1 KVM/pKVM on the L0 mainline KVM, \textbf{N-L2*}: refers to the nested guests hosted on L1 KVM/pKVM in \ccanested{}.

\begin{table}[h]
    \small
    \centering
    \caption{Microbenchmarks}
    \label{table:microbenchmark_desc}
    \begin{tabular}{|l|p{6.2cm}|}
        \hline
        \textbf{Name}  & \textbf{Description} \\ \hline
        Hypercall & Transition from the VM to the hypervisor and return to the VM immediately. Measures bidirectional transition cost between hypervisor and VM.\\ \hline
        Virtual IPI & Issue a virtual IPI from a vCPU to another vCPU on a different CPU. Measures the time between sending the virtual IPI and receiving vCPU handling it. \\ \hline
        I/O Kernel & Trap from the VM to the emulated interrupt controller and then return to the VM. Measures the cost of accessing I/O devices emulated in the hypervisor OS kernel. \\ \hline
        I/O User & Trap from the VM to the emulated UART and then return to the VM. Measures the cost of accessing I/O devices emulated in the hypervisor OS user space. \\ \hline
    \end{tabular}
\end{table}

\begin{comment}
\subsection{Microbenchmark Results}
\label{sec:eval:micro}

\begin{table*}[t]
\small
\centering
\caption{Microbenchmark (nanosecond)}
\label{table:microbenchmark}
\resizebox{0.8\textwidth}{!}{
\begin{tabular}{|c|c|c|c|c|c|c|}
\hline
\textbf{L0} & \textbf{L1} & \textbf{L2} &
\textbf{Hypercall} &
\textbf{Virtual IPI} &
\textbf{I/O kernel} &
\textbf{I/O user} \\
\hline

KVM (nVHE) & VM (no-hyp) & -- 
& 1,557.17 & 6,451 &  1,902 & 4,976 \\
\hline

pKVM & pVM & -- 
& 266.8 & 7,128.6 & 2,462.1 & 5,844.6 \\
\hline

\multirow{2}{*}{KVM (nested)}

& VM (nVHE) & Nested VM 
& 58,827.0 & 104,353.5 & 60,777.1 & 124,850.6 \\
\cline{2-7}

& pKVM (nVHE) & Nested pVM 
& 14,943.0 & 111,079.1 & 66,075.2 & 170,281.1 \\
\hline

\multirow{2}{*}{\ccanested{}}

& VM (nVHE) & Nested VM 
& 21,176.8 & 59,454.5 & 25,521.6 & 58,143.8 \\
\cline{2-7}

& pKVM (nVHE) & Nested pVM 
& 2,567.1 & 61,573.4 & 25,475.2 & 65,119.5 \\
\hline

\end{tabular}
}
\end{table*}
\end{comment}

\subsection{Microbenchmark Results}
\label{sec:eval:micro}

\begin{table}[t]
\small
\setlength{\tabcolsep}{2pt}
\centering
\caption{Microbenchmark (nanosecond)}
\label{table:microbenchmark}
\begin{tabular}{|c|c|c|c|c|}
\hline
\textbf{Setup} &
\textbf{Hypercall} &
\textbf{Virtual IPI} &
\textbf{I/O kernel} &
\textbf{I/O user} \\
\hline

VM
& 1,557.17 & 6,451 &  1,902 & 4,976 \\
\hline

pVM 
& 266.8 & 7,128.6 & 2,462.1 & 5,844.6 \\
\hline

L2 VM 
& 58,827.0 & 104,353.5 & 60,777.1 & 124,850.6 \\
\hline

L2 pVM  
& 14,943.0 & 111,079.1 & 66,075.2 & 170,281.1 \\
\hline

N-L2 VM
& 21,176.8 & 59,454.5 & 25,521.6 & 58,143.8 \\
\hline

N-L2 pVM
& 2,567.1 & 61,573.4 & 25,475.2 & 65,119.5 \\
\hline

\end{tabular}
\end{table}

We use the kvm-unit-tests~\cite{kvm-unit-tests} microbenchmark to quantify low-level operations listed in \autoref{table:microbenchmark_desc}. \autoref{table:microbenchmark} presents the results of L1 and L2 VMs running on mainline KVM without protection, and L1 and L2 pVMs running on the pKVM hypervisor. For the L1 experiments, we configured the L1 with 2 vCPUs and 1~GB RAM; for the L2 experiments, we configured the L1 with 4 vCPUs and 4~GB RAM and the L2 with 2 vCPUs and 1~GB RAM. We ran the benchmark 10 times and provided the average performance.

% \autoref{table:microbenchmark} shows that \ccanested{} doesn't introduce any additional overhead when running a non-nested VM compared to vanilla CCA.

\autoref{table:microbenchmark} shows that the hypercall latency of pVMs is consistently faster than that of unprotected VMs across all evaluated scenarios. This discrepancy arises from differences in the hypercall handling mechanisms. Specifically, the hypercalls generated by kvm-unit-tests are handled by the pKVM hypervisor executing at EL2 (or vEL2 in nested virtualization configurations), whereas in KVM with nVHE, the hypercalls are handled in the EL1 host context. pKVM returns to the pVM directly from EL2 after hypercall handling and does not require a context switch to EL1 states, as KVM does, which incurs additional overhead.

In addition, the L2 hypercall performance of \ccanested{} outperforms the mainline KVM in both VMs and pVMs. %When the L2 guest issues a hypercall, control is transferred to L0. The L0 subsequently injects a corresponding virtual hypercall into the L1 hypervisor, thereby enabling L1 to continue processing the operation. L1's hypercall handling operations introduce additional traps to L0. For instance, the L1 hypervisor executes system-register-accessing instructions to context switch between the L2 and the L1 host. In \ccanested{}, the traps incurred by instruction execution are handled within the RMM, which outperforms KVM due to the simpler exception handling paths. }
The hypercall handling process requires multiple traps to L0: the initial transition occurs when L2 issues an \textit{hvc}, and the final transition occurs when L1 executes an \textit{eret}, returning to L2. During the middle, the L1 in KVM nVHE executes system-register-accessing instructions in context switches between its host and L2. In \ccanested{}, the instruction emulation for each trap is provided by the RMM upon Realm exit and completes immediately thereafter. In contrast, KVM necessitates longer critical paths for instruction emulation than RMM does, since it requires a transition to the host, which takes extra time to configure the execution environment. On top of this, the cost of emulating the \textit{hvc} and \textit{eret} instructions accounts for the majority of the hypercall overhead, because a context switch between the vEL1 and vEL2 states is required. Specifically, in contrast to CCA, which assigns purely virtual interrupts to timers, KVM supports forwarded physical interrupts for virtual timers~\cite{forwarded-physical-irqs}. We found that this results in much higher overhead than in the CCA environment due to the complex control logic for managing the hardware-mapped timer interrupt state.

In a virtualization context, the virtual IPI benchmark involves (1) the sender vCPU's invocation of the \textit{MSR} instruction that programs the vGIC to send a virtual IPI, which leads to a VM exit, (2) the hypervisor handles the \textit{MSR} by issuing an IPI to force-trap the receiver vCPU to the hypervisor, and (3) the hypervisor injects a virtual IPI to the receiver vCPU. In both pKVM and KVM, the benchmark results in context switching to the host for interrupt virtualization. Consequently, compared with hypercalls, KVM configurations exhibit superior performance relative to pKVM. This performance gap is mainly caused by the protection mechanisms used by pKVM, which limit host access to memory through stage-2 address translation, thereby increasing TLB pressure and adding extra overhead.
%the pKVM cases perform slightly worse than the nVHE cases because of the additional complexity introduced by the pKVM implementation.
In a nested virtualization environment, to emulate artifact (2), the L0 hypervisor injects a virtual IPI into the guest to switch from L2 to L1, in order to execute the L1 hypervisor, which subsequently injects a virtual interrupt to L2. As outlined previously, the vEL2/vEL1 transition mechanism is less costly in \ccanested{} than in KVM. Due to this more efficient fault-injection pathway, \ccanested{} performs faster than KVM for virtual IPI.
%as well as the instruction emulation involved in the process, 
% achievable under \ccanested{}

Finally, the I/O kernel and I/O user benchmarks require processing on the host for both pKVM and KVM; for the same reason as virtual IPI, pKVM performs worse than KVM for L2. On the other hand, \ccanested{} outperforms KVM in these benchmarks, due to the shorter critical paths required to handle nested virtualization events in L0 and less costly vEL1/vEL2 switches, consistent with the behavior observed in prior benchmarks.

\subsection{Application Benchmark Results}
\label{sec:app_bench}

\begin{comment}
\begin{figure*}
    \centering
    \footnotesize
    \includegraphics[width=1.0\textwidth]{figures/app-chart.pdf}
    \caption{Application Benchmark (all values normalized to the L1-VM counterparts) \todo{ put all raw data, including BM, in a table, in the appendix.}}
    \label{fig:app-bench}
\end{figure*}
\end{comment}

\begin{figure*}[!tbp]
  \centering
  \subfloat[Application Benchmark (all values normalized to the L1-VM counterparts)\label{fig:app-bench}]{\includegraphics[width=0.68\textwidth]{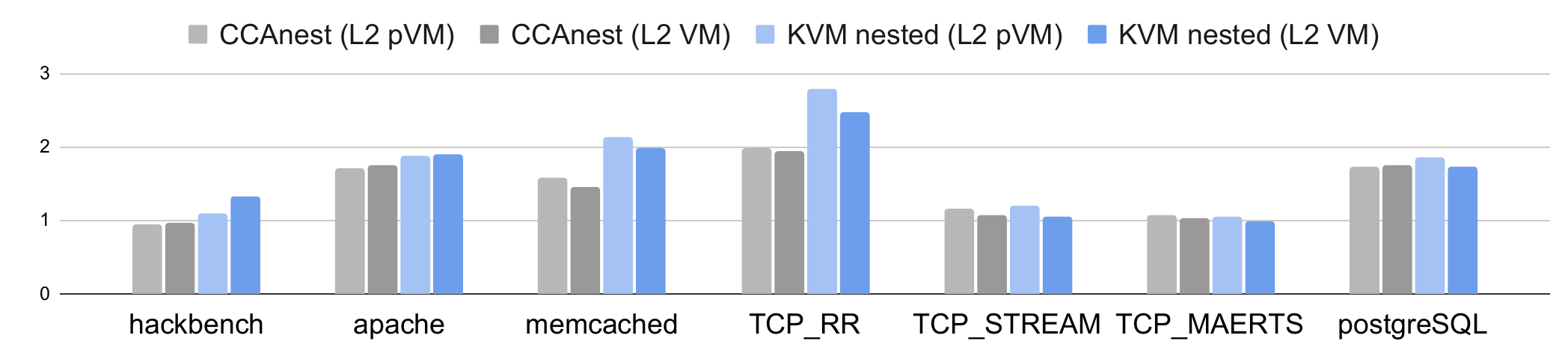}}
  \subfloat[Multi-VM Benchmark (normalized to single VM)\label{fig:multi-vm-bench}]{\raisebox{0mm}{\includegraphics[trim={0mm} {6mm} {0mm} {0mm}, width=0.32\textwidth]{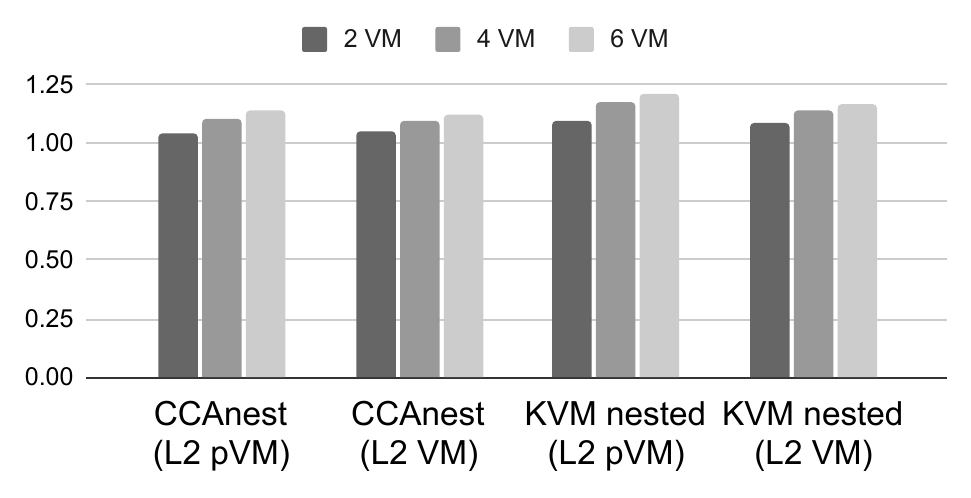}}}
  \caption{Application and Multi-VM Benchmark}
\end{figure*}

\begin{table}[h]
    \small
    \centering
    \caption{Application Benchmarks}
    \label{table:appbenchmark_desc}
    \begin{tabular}{|l|p{6.0cm}|}
        \hline
        \textbf{Name}  & \textbf{Description} \\ \hline
        Hackbench & Hackbench v2.8 using Unix domain sockets and 20 process groups running in 5000 loops, measuring the total time spent. \\ \hline
        Netperf & Netperf v2.7.0 server running with default parameters. Client runs in three modes: TCP\_RR (1B), TCP\_STREAM (1K), and TCP\_MAERTS (1K), measuring throughput. \\ \hline
        Memcached & Memcached v1.6.29 using default configuration. Client uses the memtier benchmark v2.2.2 with its default parameters, measuring the number of  operations per second. \\ \hline
        Apache & Apache v2.4.65 web server serving 1K page. Client runs the wrk v4.1.0 using 100 concurrent connections on 10 threads, measuring the number of handled requests per second  \\ \hline
        PostgreSQL & PostgreSQL 17.7 using default configuration. Client runs pgbench 16.13 using 40 concurrent connections on 10 threads performing read/write operation in ratio of 10:1, measuring the number of transactions per second \\ \hline
    \end{tabular}
\end{table}

\begin{table*}[t]
\centering
\small
\caption{Application Benchmark in Raw Number.} 
%VM: VM hosted on KVM, pVM: VM hosted on pKVM, L2-VM/pVM: L2 hosted on KVM, N-L2-VM/pVM: L2 hosted on \ccanested{}.}
\label{appendix:raw:app:results}
\begin{tabular}{|c|c|c|c|c|c|c|c|}
\hline
\textbf{Setup} &
\begin{tabular}[c]{@{}c@{}}\textbf{Hackbench} \\ Time $\downarrow$\end{tabular} &
\begin{tabular}[c]{@{}c@{}}\textbf{Apache} \\ Req/s $\uparrow$\end{tabular} &
\begin{tabular}[c]{@{}c@{}}\textbf{Memcached} \\ Op/s $\uparrow$\end{tabular} &
\begin{tabular}[c]{@{}c@{}}\textbf{STREAM} \\ Mbps $\uparrow$\end{tabular} &
\begin{tabular}[c]{@{}c@{}}\textbf{MAERTS} \\ Mbps $\uparrow$\end{tabular} &
\begin{tabular}[c]{@{}c@{}}\textbf{RR} \\ Trans/s $\uparrow$\end{tabular} &
\begin{tabular}[c]{@{}c@{}}\textbf{PostgreSQL} \\ TPS $\uparrow$\end{tabular} \\
\hline

% Bare Metal 
% & 17.55 & 17,596.74 & 93,698.80 & 9,385.07 & 2,183.08 & 10,276.88 & 6,207.30 \\
% \hline

VM
& 18.68 & 14,200.07 & 125,078.52 & 9,294.03 & 2,128.19 & 6,899.83 & 5,294.38 \\
\hline

pVM
& 18.43 & 13,197.79 & 121,837.43 & 8,852.93 & 1,690.12 & 6,292.33 & 5,060.72 \\
\hline

L2-VM 
& 24.73 & 7,506.87 & 63,041.83 & 8,793.72 & 2,136.69 & 2,785.10 & 3,054.99 \\
\hline

L2-pVM 
& 20.23 & 7,026.73 & 57,176.58 & 7,434.44 & 1,596.22 & 2,250.27 & 2,724.11 \\
\hline

N-L2 VM
& 17.85 & 8,133.47 & 86,483.80 & 8,679.04 & 2,076.45 & 3,567.00 & 3,014.34 \\
\hline

N-L2 pVM
& 17.59 & 7,766.59 & 77,142.61 & 7,587.22 & 1,588.86 & 3,165.88 & 2,919.55 \\
\hline

\end{tabular}
\end{table*}

We ran the application benchmarks listed in \autoref{table:appbenchmark_desc} to measure performance on real-world workloads. We used two different configurations for our measurements: (1) L1-VM: running in a 2-vCPU guest OS with 4~GB RAM on top of host hypervisor capped with 4 cores and 8~GB RAM, and (2) L2-VM: running in a 2-vCPU nested guest OS with 4~GB RAM on top of guest hypervisor, which uses 4 vCPUs with 8~GB RAM, while the host hypervisor is capped with 6 cores and 12~GB RAM. 
For L1/L2 setup, L0 runs Ubuntu 24.04, while L1/L2 runs Buildroot version 2025.08. All VMs use virtio network devices with the vhost backend, employ bounce buffering, and are connected to the hypervisor via a bridge network. \autoref{fig:app-bench} presents the results of application benchmarks. All L2-VM performance is normalized relative to its L1-VM counterpart, with lower values indicating less overhead. We ran each workload 10 times and measured the average performance. %We did not normalize L2-VM results to the performance of bare-metal with 2 CPUs to avoid confusion. The NIC driver for the hardware creates dedicated TX/RX threads that contend with application threads, resulting in worse performance on the 2-CPU setup on bare-metal than with L1-VMs.
To show trends in virtualization costs, L2-VM results were not normalized to a bare-metal setup with 2 CPUs as baseline. In this bare-metal setup, the hardware NIC driver's TX/RX threads contend with application threads, degrading performance to levels below those of L1-VMs. We analyze the results in more detail in \autoref{sec:eval:baremetal}.

\ccanested{} outperforms KVM in L2 configurations because it is more efficient at micro-level operations, as shown earlier. For multiprocessor workloads, including Hackbench, Memcached, and Apache, \ccanested{}'s more efficient virtual IPI handling yields better L2 performance than KVM. I/O intensive workloads benefit from \ccanested{}'s more efficient virtual interrupt injection (due to a faster vEL1/vEL2 switch). The effect is most obvious in TCP\_RR, whose RX path is sensitive to virtual interrupt delivery latency.
%due to the more efficient vEL1/vEL2 switch mechanism

%sFor PostgreSQL, \ccanested{} performs similarly to KVM. PostgreSQL is more memory-intensive than other workloads, as it allocates as much of the available memory as possible to cache data and indexes. This increased memory requirement leads to a substantial number of page faults during L2 execution in the shadow RTT, which in turn triggers frequent and expensive context switches to the L0 KVM host for RTT allocation and updates to resolve these faults. Consequently, the resulting overhead dominates and diminishes the advantages of \ccanested{}, whose more efficient exit handling would otherwise involve only the participation of the RMM.
%

\autoref{appendix:raw:app:results} presents the raw performance results. Admittedly, L2's performance is substantially inferior to that of L1. This degradation can be attributed to the overhead introduced by the bridged virtio-network configuration, in which packet transmissions are sequentially processed by the network stacks of L2, L1, and L0. We anticipate that this overhead could be mitigated with network device passthrough; this evaluation is left for future work.

\subsection{Bare-Metal Performance}
\label{sec:eval:baremetal}

As noted in \autoref{sec:app_bench}, the L1-VM configuration outperformed the bare-metal setup with 2 CPU cores in I/O-intensive workloads, such as Memcached. On the Jetson platform, the NIC driver spawns multiple dedicated kernel threads to process TX and RX traffic. The 2-core bare-metal setup introduces high CPU contention between user-space application processes and the driver's packet-handling kernel threads. Conversely, this contention is absent in VM configurations because the vCPUs and the host's network kernel threads are scheduled on distinct physical cores. 
To investigate further, we evaluated Memcached and Apache performance on bare metal. We use two different experimental setups:

\begin{enumerate}
\item Dedicated CPUs: The machine is configured with all available CPUs. Memcached is pinned to two specific CPUs, while kernel threads created by the NIC driver are pinned to the other CPUs.
\item Shared CPUs: The machine is configured with two CPUs. Memcached and the kernel threads created by the NIC driver share the CPUs.
\end{enumerate}

As shown in \autoref{table:app_baremetal}, the Dedicated CPUs setup can provide 1.15x and 1.85x throughput improvements compared to the shared CPUs setup. The results confirm that CPU contention between the driver's kernel threads and the application can cause significant overhead under stressed workloads.

\begin{table}[h]
    \small
    \setlength{\tabcolsep}{2pt}
    \centering
    \caption{Application performance on bare-metal machine}
    \label{table:app_baremetal}
    \begin{tabular}{|l|l|l|}
        \hline
        \textbf{Setup} & \textbf{Apache (Req/s)} & \textbf{Memcached (Op/s)} \\ \hline
        \textbf{Dedicated CPUs} & 20323.9 (1.15x) & 173292.9 (1.85x) \\ \hline
        \textbf{Shared CPUs} & 17596.74 & 93698.80 \\ \hline
    \end{tabular}
\end{table}

\subsection{Multi-VM Benchmark Results}

\begin{comment}
\begin{figure}
    \centering
    \includegraphics[scale=0.45]{figures/multi-vm-chart.pdf}
    \caption{Multi-VM Benchmark (normalized to single VM)}
    \label{fig:multi-vm-bench}
\end{figure}
\end{comment}

%\todo{test two pKVM versions: array-based v.s. S2PT-based ownership tracking.}

We also measured the performance of multiple L2 instances running concurrently. We tested Hackbench running in parallel on multiple multiprocessor VMs to evaluate \ccanested{}'s scalability. We tested Hackbench using the same parameters as in \autoref{table:appbenchmark_desc} on 1, 2, 4, and 6 VMs, each configured with 2 vCPUs and 512~MB of memory. \autoref{fig:multi-vm-bench} shows the results for each profile, with performance normalized to its corresponding single-VM setup. The results show that latency distributions across configurations follow a similar trend, indicating that \ccanested{} scales multi-VM executions similarly to KVM.
%compared to KVM, \ccanested{} does not introduce additional scalability bottlenecks for multi-VM workloads.

\subsection{pVM Migration Evaluation}
\label{sec:eval:migration}

% \begin{table}[h]
%     \small
%     \centering
%     \caption{Dead Migration Overhead for pVM and nVHE-VM \todo{merge}}
%     \label{table:migration}
%     \begin{tabular}{|l|l|l|}
%         \hline
%         \textbf{(in milliseconds)} & \textbf{save} & \textbf{restore} \\ \hline
%         \textbf{nVHE-VM} & 23,875 & 18,502 \\ \hline
%         \textbf{pVM} & 67,752 & 100,121 \\ \hline
%     \end{tabular}
% \end{table}

We follow the design proposed in previous work~\cite{yang24apsys,pcca2026tc}, which retrofits the legacy migration mechanisms in the commodity virtualization software stack to support the migration of pVMs. We extend the pKVM hypervisor to add hypercalls to import and export a pVM's vCPU state and memory. We also extend the host Linux, integrated with pKVM, to wrap the memory export/import hypercalls as ioctl system calls. We port and extend QEMU (with 105 LoC) to support pKVM and provide the migration logic to use hypercalls by implementing ioctl system calls where access to the pVM's private state is needed. Since the host, including the Linux kernel and QEMU, is deemed untrusted by the pKVM hypervisor, pKVM applies encryption before exports and decryption after imports. The prototype currently supports dead migration of pVMs. We added 1,457 LoC to pKVM to support migration, including 800 LoC for an AES library~\cite{tinyaes} that was linked to the pKVM hypervisor to provide cryptographic support.

For evaluation, we use a fixed AES key during all exports and imports. We save a snapshot of a Linux pVM (2 vCPUs, 2~GB of memory) that runs on pKVM on bare metal, and resume it on \ccanested{} as an L2 pVM; we do the same for an unprotected VM of the same configuration.
The total time taken to (1) save a VM snapshot and (2) resume from the saved snapshot is 167,873 ms for pVM and 42,377 ms for the unprotected VM. Cryptographic operations performed on each migrated page dominate the added migration overhead, significantly increasing pVM migration latency. Optimizing CVM migration performance is an active area of research~\cite{yang24apsys,cpc24atc,pcca2026tc,livhpc24} that we leave for future work.
% \autoref{table:migration} presents the total time taken to (1) save a VM snapshot and (2) resume from the saved snapshot.
%\todo{write-up.}
%The migration of pVMs incurs higher overhead than KVM: pVM save is about 2.8$\times$ slower than nVHE-VM save, and pVM restore is about 5.4$\times$ slower than nVHE-VM restore. In \ccanested{}, the cost of hypercalls invoked during migration is amplified because the RMM must inject them into L1. Restore for pVM is slower still, \todo{update.}

%because each restored page must be marked and converted back into the protected/encrypted guest-memory state, adding further per-page ioctl overhead. 
%unlike a normal nVHE-VM, a pVM prevents QEMU from directly inspecting protected guest memory, so QEMU must rely on additional ioctl calls to obtain guest pages during save. This cost is amplified in a nested virtualization environment because these calls require hypercall injection. 

\subsection{Boot-Time Analysis}

\begin{table*}[t]
\small
\centering
\caption{L1/L2 guest boot time (seconds)}
%\\ VM, pVM: L2-VM/pVM: L2 hosted on KVM, N-L2-VM/pVM: L2 hosted on \ccanested{}.}
\label{table:boot}
\begin{tabular}{|c|c|c|c|c|c|c|}
\hline
\textbf{Setup} & \textbf{VM} & \textbf{pVM} & \textbf{L2 VM} & \textbf{L2 pVM} & \textbf{N-L2 VM} & \textbf{N-L2 pVM} \\ \hline
\textbf{Time} & 1.750 & 2.754 & 9.122 & 14.201 & 11.393 & 15.859 \\ \hline
\end{tabular}
\end{table*}

To evaluate the launch latency of L2 guests on \ccanested{}, we evaluate the time from VM launch to the appearance of the login prompt. %For an L2 VM, this duration spans from its execution within the guest hypervisor to the presentation of the L2 login prompt.
\autoref{table:boot} shows that pVMs require longer boot times compared to VMs. The overhead comes from the underlying memory protection mechanism that pKVM uses to unmap pVMs’ private memory from the host's S2PT, %preventing the host from accessing pVM memory and
leading to extra overhead during the pVM boot process.
L2 takes much longer to boot than L1. This performance gap stems from frequent shadow page faults during L2's startup, which we address by employing a demand-paging scheme to construct shadow RTT mappings. \ccanested{} performs worse than KVM. %As mentioned, the process involves the host hypervisor's \textit{shadow PTW} traversing the L1-managed S2PT and injecting page faults back into the L1 guest hypervisor if the L2-gPA is unmapped. Frequent S2PT traversal and fault injection significantly increase L2 boot time.
%
%The L2 VM hosted by \ccanested{} requires a longer boot time than the L2 VM hosted by KVM-nested. Specifically, for L2-pVM and L2-VM cases, \ccanested{}'s boot times are 1.24$\times$ and 1.11$\times$ longer than those of KVM-nested.
This behavior arises because \ccanested{} inherits Arm CCA's design that relies on the host for memory allocation, thereby necessitating more intricate host–RMM interactions during page fault handling that are not present in KVM.

\begin{table}[h]
    \small
    \centering
    \caption{L2 guest boot time (seconds) with sw/hw-assisted PTW in \ccanested{}}
    \label{table:ptw-boot}
    \begin{tabular}{|l|l|l|}
        \hline
        \textbf{} & \textbf{hardware-assisted} & \textbf{software-based} \\ \hline
        \textbf{N-L2 VM} & 11.393 & 13.443 \\ \hline
        \textbf{N-L2 pVM} & 15.859 & 18.259 \\ \hline
    \end{tabular}
\end{table}

%To evaluate the performance efficiency of the \ccanested{} \textit{shadow PTW} mechanism, 
We also compare the L2 guest launch time of RMM using hardware-assisted shadowing with that of a purely software-based approach that dynamically maps and unmaps RTTs to the RMM's address during shadow page table walks. \autoref{table:ptw-boot} shows  that hardware assistance, accounting for the register switches and the TLB invalidation of each walk (\autoref{sec:design:mem}), reduces boot times by 15.2\% for N-L2 VMs and 13.1\% for N-L2 pVMs. The improvement arises because the hardware-assisted PTW circumvents the frequent page table operations inherent to the software-based mechanism.
\section{Security Analysis}
\label{sec:sec-analysis}

%\textbf{Tampering page table mappings.} In \ccanested{}, the host allocates granules and passes them to the RMM via RMIs. First, consider an unallocated gPA of a given \drealm{}. If the host attempts to allocate a granule that has already been assigned to a different \drealm{}. This granule must be assigned within the Realm PAS. The RMM identifies this conflict in Line 10 of \autoref{algo1}. Second, consider a gPA that is correctly allocated and mapped in a \drealm{}'s RTT but remains unmapped in a shadow RTT; if the host attempts to allocate a new granule from the NS PAS to map to that shadow RTT. The \texttt{gpa\_to\_granule} array must contain an entry for the gPA that maps to an allocated granule. The RMM detects this potential attack in Line 18 of \autoref{algo1}.

%analyze two directions:
%1. preserve L1's security guarantees
%2. preserve CCA's existing security guarantees

\ccanested{} is designed to achieve two primary security objectives: (1) to guarantee that the protection mechanisms enforced by the guest hypervisor are faithfully realized during execution within a Realm, and (2) to do so while preserving Arm CCA's security invariants. We consider two types of attackers: a host (L0) attacker and an L1 host attacker within a Realm. %Both aim to compromise the confidentiality or integrity of the L1 or L2 CVM.
We further consider an untrusted Realm that could tamper with the RMM or other Realms. 

%\noindent \textbf{Attack Surface of the Extended RMM.}

%\subsection{Enforcing L2 protection}
\noindent \textbf{Enforcing CCA's invariants.} \ccanested{} preserves the isolation guarantees of CCA between Realms and the host. The RMM protects each Realm's CPU context from a malicious L0 host by storing it in the REC and VNCR within the Realm world. Because the host cannot access these structures, it cannot use them to infer or modify the Realm's CPU state. The RMM assigns all private Realm memory to the Realm PAS, preventing host access. As in CCA, \ccanested{} maintains a separate RTT for each Realm to prevent it from accessing the private memory of other Realms.

As in CCA, the RMM treats both the host and all Realms as untrusted. The components that \ccanested{} adds to the RMM neither introduce new avenues for the host or a Realm to compromise the RMM nor weaken the isolation guarantees of any Realm.
%We first examine the host interface. 
The host may attempt to invoke RMIs (\autoref{table:rmi}) to supply the granules for a Realm's RTT and shadow RTTs. If the host supplies a granule already assigned to another Realm for an unmapped L1 gPA, the RMM identifies the conflicting ownership from the granule's state and rejects the request, as in CCA. If the L1 gPA is already mapped in the Realm's RTT, the RMM validates the granule supplied for the corresponding shadow RTT entry against the existing mapping. Specifically, the RMM resolves the L1 gPA through the Realm's RTT and rejects the request if the supplied granule does not match the resolved granule. Thus, the host cannot use a shadow RTT to redirect an existing mapping to a different granule.

On the other hand, an untrusted Realm could craft invalid S2PT entries that refer to L1 gPAs that map to granules it does not own. During a page table walk, before dereferencing such an address, the RMM resolves it through the Realm's RTT and checks whether the resulting granule belongs to that Realm. If the address does not resolve to an owned granule, the RMM halts the walk and treats the entry as invalid. This check prevents an untrusted Realm from exploiting the walking mechanism to access RMM memory or memory belonging to another Realm or the host.

\noindent \textbf{Enforcing the L1 hypervisor's invariants.} %The first vector involves attackers attempting to tamper with or leak CVM CPU registers. In \ccanested{}, to protect L2 CVM CPU states from the L1 host, 
The RMM interposes switches between vEL1 (where the L2 CVM and L1 host run) and vEL2, context switching the hardware to the targeted execution states. This enables an isolated vEL2 environment that a hypervisor requires to execute and ensures that the states the hypervisor manages for vEL1 (host or CVM) are isolated and reflected in hardware. An L1 host attacker may also attempt to compromise an L2 CVM's private memory. In \ccanested{}, before transferring control to the L1 host, the RMM switches to the shadow RTT corresponding to the S2PT that the L1 secure hypervisor manages for that host. This shadow RTT contains no mappings to the private memory of any L2 CVM, thus preventing the attack.
%\ccanested{} maintains a shadow RTT for each S2PT managed by the L1 hypervisor. When switching execution contexts between the L1 secure hypervisor and the L1 host, or L2 and L1, the RMM intercepts the transition and swaps the hardware's RTT base register, \textit{VTTBR\_EL2}, to point to the RTT or shadow RTT associated with the host S2PT that L1 maintains. This ensures that the L1 host's memory access is strictly confined. 
%To prevent TLB-based attacks—in which a malicious 
An untrusted L1 host may exploit stale TLB entries to bypass page-table isolation. \ccanested{} traps L1's TLB maintenance to the RMM, which then updates the corresponding shadow RTT entries and invalidates the hardware TLB. An attacker on one vCPU can fault in a mapping while the L1 secure hypervisor revokes it on another. The RMM serializes shadow RTT updates with TLB maintenance under a lock, so a revoked mapping cannot reappear in the shadow RTT. Furthermore, the RMM tags each shadow RTT and RTT with a distinct VMID, preventing TLB context leakage. 
\section{Related Work}
\label{sec:related}

\noindent \textbf{Confidential Computing Platforms:}
Android Virtualization Framework (AVF)~\cite{avf} integrates the pKVM infrastructure to host a lightweight Android OS, denoted Microdroid~\cite{microdroid}, within pVMs. Aster~\cite{kuhne26aster} extends AVF to enable Arm CCA and support hosting Microdroid within Realms. In contrast to \ccanested{}, Aster lacks the plug-and-play, direct-execution capability of heterogeneous hypervisors, complicating maintenance of commodity virtualization infrastructure. On the other hand, unlike \ccanested{}, Aster does not support direct migration of pVMs to Arm CCA, limiting cross-platform interoperability. VirtCCA~\cite{virtcca} takes an alternative direction to \ccanested{}, tasking an Arm TrustZone software to virtualize Arm CCA on non-CCA hardware.
%requires changes to the virtualization infrastructure across the stack and 

% Hecate~\cite{hecate} introduces a trusted L1 hypervisor inside an AMD SEV-SNP confidential VM to isolate nested guests from the untrusted host. In contrast, \ccanested{} extends Arm CCA with hardware-assisted nested virtualization support, enabling a general vEL2 execution environment inside Realms. Rather than requiring a custom L1 hypervisor, \ccanested{} allows existing hypervisors to execute as L1 guests while relying on CCA to provide confidentiality guarantees.

% Preamble requirements:
\begin{table*}[ht]
  \centering
  \caption{Comparison of nested virtualization support for confidential
    VMs. \yes{}: supported; \no{}: not supported.}
  \label{tab:nested-cvm-comparison}
  \small
  \begin{tabular}{@{}lcccc@{}}
    \toprule
    & \makecell{Hecate~\cite{hecate} /\\ OpenHCL~\cite{openhcl2024lpc}}
    & \makecell{Nested SEV~\cite{nestedsev26osdi}}
    & \makecell{TD Partitioning~\cite{intel2023tdxpartitioning}}
    & \makecell{\ccanested{}} \\
    \midrule
    CVM architecture
      & SEV-SNP$^{\dagger}$ & SEV / -ES / -SNP & TDX & Arm CCA \\
    \addlinespace
    Trust model (1): untrusted L0 \& L1
      & \no  & \yes & \no  & \yes \\
    Trust model (2): untrusted L0
      & \yes & \yes & \yes & \yes \\
    Unmodified L1 hypervisor
      & \no  & \no  & \no  & \yes \\
    Multiple L2 VMs
      & \no  & \yes & \yes & \yes \\
      %& \no  & \yes & \yes$^{\ddagger}$ & \yes \\
    L2 CVM migration (pVM lift-and-shift)
      & \no  & \no  & \no  & \yes \\
    \bottomrule
  \end{tabular}

  \smallskip
  {\footnotesize $^{\dagger}$\,OpenHCL additionally supports Intel TDX. \quad
   %$^{\ddagger}$\,Up to three L2 VMs per TD.
   }
\end{table*}

%Hecate~\cite{hecate} runs a custom trusted L1 hypervisor inside a SEV-SNP VM, enabling unmodified legacy operating systems to execute as nested guests while allowing the hypervisor to enforce security policies. In contrast, \ccanested{} modifies the RMM and leverages Arm's hardware nested virtualization extensions to provide a general vEL2 execution environment inside CCA Realms. Rather than introducing a custom hypervisor, \ccanested{} enables existing hypervisors to run as unmodified L1 guests and manage their own nested VMs, allowing both L1 hypervisors and their L2 guests to execute within the Realm world.
%Hecate~\cite{hecate} leverages nested virtualization to address OS/hardware compatibility issues on SEV platforms. It introduces a custom L1 hypervisor to host unmodified legacy OSes as L2 VMs within a CVM.
%\todo{discuss nested SEV\cite{nestedsev26osdi}, nested hyper-v~\cite{piotrowski2023snp}, and Intel TD partitioning~\cite{intel2023tdxpartitioning}}
Various works~\cite{nestedsev26osdi,piotrowski2023snp,hecate,openhcl2024lpc,intel2023tdxpartitioning} have extended confidential computing platforms on x86 to support nested virtualization. These systems deliver two trust models: (1) L2 trusts neither the L0 nor the L1 hypervisor, and (2) L2 only trusts the L1 hypervisor; the L0 hypervisor is untrusted. Hecate~\cite{hecate} leverages nested virtualization to run legacy OS kernels that do not support SEV-SNP in an L2 VM. Hecate supports the trust model (2). It runs a paravirtualized L1 KVM on top of an L0 Hyper-V hypervisor inside a SEV-SNP CVM. Hecate leverages AMD's VM Privilege Levels (VMPLs)~\cite{amddocs2020sevsnp} feature to execute the L1 hypervisor in an isolated environment at a higher-privilege level than the L2. Hecate does not utilize AMD's hardware virtualization extensions and therefore supports only a single L2. OpenHCL~\cite{openhcl2024lpc} adopts a similar architecture to Hecate and also supports the trust model (2) on SEV-SNP platforms. 

Recently, Nested SEV~\cite{nestedsev26osdi} generalizes the nested virtualization support to enable both trust models (1) and (2) on AMD SEV-SNP platforms to run multiple L2 VMs. To support model (1), Nested SEV virtualizes the underlying SEV-SNP hardware interface, enabling the L1 hypervisor to create an L2 in an isolated encrypted context. As with previous approaches, Nested SEV requires a paravirtualized L1 hypervisor designed for nested virtualization; the hypervisor explicitly exposes its management state, including nested page tables and VM control blocks, unencrypted to the untrusted L0 hypervisor, which shadows these structures to emulate SEV features.

Intel TDX introduces TD Partitioning~\cite{intel2023tdxpartitioning} to enable nested virtualization within CVMs under the trust model (2). Rather than exposing the hardware virtualization extensions to L1, TD Partitioning extends the trusted TDX module to provide a set of paravirtualized TDCALL APIs (e.g., vCPU configuration). TD Partitioning requires a paravirtualized L1 to use the APIs to run L2s; TD Partitioning does not support unmodified hypervisors as L1s.
%running at the highest CVM privilege level, 

Compared to prior work on x86-based confidential computing platforms, \ccanested{} enables nested virtualization for CVMs on the emerging Arm CCA platform, addressing the compatibility challenge of Arm CVMs. \ccanested{} supports running multiple L2 guests with L1 hypervisors under the two trust models. Unlike nested virtualization solutions for x86 CVMs, \ccanested{} does not require a specialized paravirtualized L1 hypervisor and supports unmodified hypervisors as L1.
%This is due to the unique design space in Arm CCA: the trusted component, the RMM, is software and is designed to be extensible. By placing nested virtualization support inside the RMM, \ccanested{} requires no paravirtualization of the L1 hypervisor. %%%%%% <--- add this to a discussion
%%It hosts either L2 pVMs on the pKVM hypervisor (model (1)) or unprotected L2 VMs (model (2)) on an L1 mainline KVM, within a Realm CVM.
For trust model (1), \ccanested{} supports pKVM as the L1 hypervisor, which hosts pVMs as L2 VMs isolated from pKVM's untrusted host kernel; the RMM extension preserves this isolation while protecting the entire Realm from the L0 hypervisor. For trust model (2), \ccanested{} supports mainline KVM as the L1 hypervisor that hosts unprotected L2 VMs; this is the case of a user who runs a hypervisor of their own inside a Realm. Unlike the x86-based solutions, \ccanested{} further supports migrating existing VMs into an Arm CCA Realm as L2. \autoref{tab:nested-cvm-comparison} summarizes the comparison of \ccanested{} with the nested virtualization solutions for x86-based CVMs.
%, providing a lift-and-shift path that addresses the compatibility challenge of Arm CVMs

%As discussed in \autoref{sec:related}, existing x86-based solutions cannot use an unmodified hypervisor as the L1 hypervisor, limiting deployability and portability.
Intel TDX, which uses an architecture similar to Arm CCA, can adopt a design analogous to \ccanested{} to extend the TDX module to emulate Intel's hardware virtualization extensions essential for hosting unmodified L1 hypervisors. On AMD SEV, by contrast, the trusted firmware runs on the AMD-SP, an out-of-band coprocessor that cannot mediate VM transitions; realizing this design would require significant architectural changes, potentially including a trusted monitor that interposes CVM exits.

Beyond nested virtualization, a line of work focuses on virtualizing Intel SGX. Past efforts~\cite{huang2017sgxxen} expose Intel SGX to guest VMs. Others~\cite{vsgx,wang2025nestedsgx} create an SGX enclave abstraction on a SEV CVM. vSGX~\cite{vsgx} relies on a separate SEV VM to emulate the SEV operations, while NestedSGX~\cite{wang2025nestedsgx} leverages the VMPL to shield an SGX-emulation layer from the untrusted host and the guest OS.
\noindent \textbf{Nested Virtualization Security.} 
%Past literature studied nested virtualization in the context of security and performance.
%\textbf{Security.} 
Zhang et al.~\cite{cloudvisor11sosp} use nested virtualization to deprivilege an untrusted Xen hypervisor within a VM, allowing a trusted L0, called Cloudvisor, to interpose VM exits and enters, thereby segregating VMs from Xen. Cloudvisor-D~\cite{cloudvisord20usenix} strengthens the CloudVisor architecture by decomposing the hypervisor into isolated components, hardening its attack surface. Cloudvisor-D leverages nested paging to isolate each component's memory accesses and uses Intel's VMFUNC~\cite{intel64ia32vol3c} extensions to facilitate nested page table switches. Both systems utilize nested virtualization to interpose on hypervisor-VM interfaces and rely on clean-slate protection mechanisms. In contrast, \ccanested{} leverages nested virtualization to host CVM frameworks that already establish hypervisor-VM isolation. 
In a different vein, Span virtualization~\cite{span17atc} introduces a multi-hypervisor architecture. It uses nested virtualization to allow multiple L1 hypervisors to co-host the same L2 VM, with each L1 offering a distinct security service, such as VM introspection, rootkit detection, or live patching.

%Span virtualization~\cite{span17atc} enables multiple L1 hypervisors to concurrently manage a single L2 guest. In this setup, L0 acts as a central coordinator that manages access control and provides management interfaces to the L1 hypervisor. This multi-hypervisor architecture enforces strict resource compartmentalization by allowing each L1 to manage only a specific subset of the L2's resources. Consequently, if an L1 hypervisor crashes or is compromised, the failure impacts only a limited resource of the L2 guest. Though Span virtualization improves L2 availability, it requires modified L1 hypervisors to coordinate with L0. Conversely, \ccanested{} focuses on running a legacy hypervisor within a realm without requiring support from the L0.

\noindent \textbf{Nested Virtualization Performance.}
Several prior works have introduced hardware performance optimizations for nested virtualization. In their seminal work, Lim et al.~\cite{neve} identify significant performance overheads in nested virtualization on Arm, stemming from the architecture's early reliance on trap-and-emulate mechanics for instruction emulation. To resolve this, the authors introduce the Nested Virtualization Extensions (NEVE), which Arm subsequently adopted into the mainstream Armv8.4-A architecture as the VNCR extensions. The turtle's project~\cite{turtles10osdi} introduces a similar idea to NEVE, redirecting VMCS reads and writes to memory to avoid trapping. %The idea was later adopted by Intel VT hardware as shadow VMCS~\cite{intel64ia32vol3c}.
More recent works~\cite{svt19isca,dmt24asplos} introduce customized hardware extensions to optimize the performance of L1/L2 context switches~\cite{svt19isca} and shadow paging~\cite{dmt24asplos}.

%Another hardware-assisted approach, SVt~\cite{svt19isca}, leverages simultaneous multithreading (SMT) to execute the L1 and L2 on separate SMT threads within the same physical core, but one hardware thread is running at any point in time. Switching between L2 and L1 simply requires stopping one thread and starting the other one, replacing the save-and-restore of hardware registers. However, this approach requires hardware extensions that enable the L1 thread to directly read and manipulate the L2 thread's registers, enabling L1 to manage its hosted VMs' hardware state directly.

%While previous approaches target context switch overheads, pvDMT~\cite{dmt24asplos} introduces customized hardware and a paravirtualized hypervisor to bypass multi-dimensional page table walk overheads. To replace complex page walks, hypervisor directly allocates Translation Entry Areas (TEAs) — contiguous L0 physical memory regions — for both L1 and L2 guests. TEAs store the actual last-level PTEs in the sequential order of their corresponding virtual pages. This allows the MMU to locate translations instantly using an index offset. Consequently, translating an L2 virtual address to an L0 physical address requires at most three memory references, entirely eliminating expensive shadow paging synchronization. However, this it requires customized hardware MMU extensions to look up these TEAs.

Others introduce software approaches to optimize the performance of nested virtualization. DVH~\cite{dvh20asplos} allows L2 to directly use virtual devices exposed by L0, removing L1 from the critical paths of I/O virtualization. HyperTurtle~\cite{hyperturtle25atc} securely offloads L1's performance-critical operations, such as memory management and network I/O, via eBPF to L0. Similarly, others~\cite{dichotomy16vee,freeturtles23cloud} allow L2s to run directly on L0. These optimizations are complementary to \ccanested{}; however, adopting them significantly bloats the TCB. JANUS~\cite{janus2026osdi}, PVM~\cite{pvm23sosp} and CKI~\cite{cki25eurosys} leverage nested virtualization to host micro-VMs in L2 on shared IaaS platforms. To optimize performance, these systems co-design the guest kernel within the L2 and the L1 hypervisor using a paravirtualization approach to avoid costly trapping to the L0 hypervisor. In contrast, \ccanested{} focuses on hosting an unmodified L1 hypervisor and L2 guests within a Realm on Arm CCA hardware.

\noindent \textbf{Arm CCA:}
%Shelter~\cite{shelter} modified the EL3 Monitor to protect userspace applications in a Realm without trusting the Realm.
%Shelter has a stronger adversary model than CCA, which assumes a trusted RMM, but its protection is limited to userspace applications.
%In contrast, \ccanested{} retains CCA's threat model and can protect an entire pVM from an untrusted Realm, enabling secure execution of a full OS rather than only userspace applications.
%Other works enhanced the security and performance of Realms, and could be integrated with \ccanested{}.
%Core-gapped confidential VMs~\cite{core-gapped} modified the CCA-based KVM hypervisor to isolate CPU cores running mutually untrusted %entities to defend against same-core side-channel and microarchitectural attacks.
%\ccanested{} could integrate this design to protect a D-Realm from the untrusted L0 hypervisor and other Realms.
%ACAI~\cite{acai} enabled realms to access accelerators via Direct Memory Access (DMA) securely.
%\ccanested{} could employ this design to enable D-Realms' usage of accelerators via DMA to enhance the performance.
Beyond its standard host-Realm protection paradigm, prior work has adapted Arm CCA for various other security use cases. Shelter~\cite{shelter} extends the EL3 monitor to protect userspace applications within a Realm from its untrusted guest OS. %While Shelter assumes a stronger adversary model than Arm CCA (which trusts the RMM), its protection is restricted to userspace. In contrast, \ccanested{} retains CCA’s threat model while protecting an entire pVM from an untrusted Realm, thereby enabling secure execution of a full guest OS.
%Other complementary frameworks could integrate with \ccanested{} to enhance security and performance. For instance, 
Core-gapped confidential VMs~\cite{core-gapped} modify the RMM on Arm CCA to isolate the CPU cores used by CVMs from those used by the KVM host, thereby mitigating same-core side channels. RContainer~\cite{rcontainer25ndss} and BlazeVMM~\cite{blazevmm} utilize Arm CCA to host secure containers and microVMs, respectively.
%ACAI~\cite{acai} moves SMMU management from the untrusted host to the trusted EL3 monitor to securely control accelerators' access to Realm memory.
To reduce the attack surface, Cubevisor~\cite{cubevisor24acsac} retrofits Arm CCA to exclude the RMM from the TCB, instead trusting EL3 to enforce Realm protection.

%\todo{ACAI statement is vague.}
\section{Discussion}
\label{sec:discuss}

%\todo{if we have space, migrate old discussion that walks L1-managed S2PT with at, tell it needs hardware extensions to work}

\noindent \textbf{DMA Protection and Device Passthrough.}
Arm provides an IOMMU, called the System Memory Management Unit (SMMU)~\cite{ArmSMMUv3Spec}, to address DMA attacks. In systems with Arm CCA, the SMMUs are extended to check the GPT to restrict DMA accesses. \ccanested{} retains the same memory protection scheme as the CCA baseline, ensuring that host devices cannot access Realm memory. A recent effort~\cite{pkvm-smmu-patch} brings Arm CCA-like host DMA protection to pKVM. Lacking GPT extensions, it relies on the trusted pKVM hypervisor to manage the SMMU and page tables and to restrict the host device's access. The \ccanested{} prototype lacks an SMMU interface for the L1 pKVM. To enable in-guest DMA protection, the RMM could be extended to expose a vIOMMU-like abstraction~\cite{viommu11atc} to Realms—we leave this to future work. Arm CCA has recently introduced an architectural extension, referred to as RME-DA~\cite{ArmRmmSpecV1}, to enable device passthrough in Realms. To our knowledge, support for RME-DA for Realms is currently missing on both the Linux host and the RMM. We plan to address the limitation in the future.

\noindent \textbf{Attestation.}
Our nested virtualization architecture naturally introduces two existing attestation domains: CCA Realm attestation provided by the RMM and Android AVF attestation provided by pKVM for pVMs. In our nested setup, where pKVM executes as an L1 hypervisor inside a CCA Realm, these two attestation mechanisms can potentially be composed into a chained trust model. In such a design, the RMM would first attest the L1 pKVM Realm instance, after which the L1 pKVM could perform its existing pVM attestation flow for the hosted L2 pVM. This would allow the attestation report for the nested pVM to be cryptographically linked to the original CCA attestation chain, extending trust from the hardware Root of Trust to the nested L2 guest.

\noindent \textbf{Realm Planes.} The RMM 1.1 specification~\cite{ArmRmmSpecV1} introduces planes, which divide a Realm into multiple execution environments. Each plane runs at EL1 and EL0; the planes share the Realm's gPA-to-hPA translations but have separate memory access permissions. A privileged plane, P0, decides which plane runs next, accesses the register state of the other planes, and controls their memory permissions, while the RMM is the only software that interposes between planes. Planes resemble VMPLs on SEV-SNP and TD Partitioning on TDX: software in P0 can host and isolate other software within the Realm, but it must be written against the plane interface. Planes do not provide EL2 or Arm VE to a Realm, so an unmodified hypervisor such as KVM or pKVM cannot use them to run its guests. \ccanested{} addresses this limitation and is complementary to planes.

\section{Conclusion}
\label{sec:conclude}

\begin{comment}
We presented \ccanested{}, a new system that enables hosting secure hypervisors built for legacy Arm platforms with VE support. \ccanested{} employs a nested virtualization approach to transparently execute secure hypervisors within Realms. \ccanested{} inherits Arm CCA's underlying design principles and introduces a novel hardware-assisted memory shadowing mechanism to preserve its small attack surface. %The \ccanested{} prototype supports hosting an unmodified pKVM hypervisor, enabling it to manage Linux CVMs. For the first time, our work enables nested virtualization on Arm CCA, allowing unmodified L1 hypervisors to host and migrate VMs or CVMs with heterogeneous abstractions.
%on an Arm CCA platform.
To the best of our knowledge, \ccanested{} is the first system to enable nested virtualization on Arm CCA, allowing unmodified L1 hypervisors, either the mainline KVM or pKVM, to migrate and host multiple Linux VM and CVM guests built on heterogeneous abstractions.
\end{comment}
We presented \ccanested{}, to our knowledge the first system to run unmodified hypervisors within Arm CCA Realms. \ccanested{} bridges the divide between Arm's two confidential computing ecosystems: it transparently hosts unmodified VE-based hypervisors—both mainline KVM and pKVM—within CCA Realms, allowing them to concurrently execute and migrate multiple VM and CVM guests running commodity Linux and applications, without changes to established software stacks. To retain CCA's security guarantees under nested execution, \ccanested{} introduces a hardware-assisted memory shadowing mechanism that preserves a small attack surface. By reconciling legacy VE-based confidential computing solutions with CCA, \ccanested{} offers the Arm ecosystem a seamless path to bring deployed confidential workloads onto emerging hardware.

\bibliographystyle{ACM-Reference-Format}
\bibliography{references}

%% Generative AI Usage: the CFP requires every use of generative AI to be
%% disclosed. AI-generated or substantially rewritten content needs this
%% section, which must name the tools, identify the affected parts, and
%% explain how the output was validated. The CFP places it after the
%% 12-page main content and the bibliography. It moves to a new column only when
%% fewer than eight lines remain, so that its heading is never squeezed below
%% the last reference and the section is not pushed onto a page of its own.
%\par\ifdim\dimexpr\pagegoal-\pagetotal\relax<8\baselineskip \newpage\fi
%\section*{Generative AI Usage}
%The authors used Claude to facilitate editing of this paper. With the tool, the authors fixed grammatical and presentation issues throughout the paper, reworded or drafted the title and passages, polished figure formatting, organized bibliography entries, and formatted the manuscript. The authors reviewed and revised all AI-assisted materials, including text and figures, and checked them against the actual system implementation and experiments. 

\end{document}